\documentclass[
superscriptaddress,
preprintnumbers,
twocolumn,
nofootinbib,
amsmath,amssymb,
aps,
prd,
]{revtex4-2}

\usepackage{preamble}

\begin{document}
\preprint{RESCEU-32/26}

\newcommand*{\diff}{\,\mathrm{d}}
\newcommand*{\iu}{\,\mathrm{i}}
\newcommand*{\e}{\,\mathrm{e}}

\date{\today}

\author{Daiki Watarai
\orcidlink{0009-0002-7569-5823}}
\affiliation{TAPIR, Walter Burke Institute for Theoretical Physics, California Institute of Technology, Pasadena, CA 91125, USA}
\affiliation{Research Center for the Early Universe (RESCEU), Graduate School of Science, The University of Tokyo, Tokyo 113-0033, Japan}
\author{Andrew Laeuger 
\orcidlink{0000-0002-8212-6496}} 
\affiliation{TAPIR, Walter Burke Institute for Theoretical Physics, California Institute of Technology, Pasadena, CA 91125, USA}
\author{Yanbei Chen 
\orcidlink{0000-0002-9730-9463}}
\affiliation{TAPIR, Walter Burke Institute for Theoretical Physics, California Institute of Technology, Pasadena, CA 91125, USA}

\begin{abstract}
Black hole ringdown signals can contain various contributions, including linear and quadratic quasinormal modes, late-time tails, and source-dependent components.
Rather than focusing on these individual contributions, we discover a nearly universal temporal structure shared by post-peak waveforms.
Using an accurate numerical-relativity surrogate waveform model, we perform a singular value decomposition (SVD) of post-peak signals from nonprecessing binary black hole mergers with different progenitor parameters but identical remnant spins.
We find a pronounced hierarchy in the singular values, particularly for the dominant $(\ell,m)=(2,2)$ mode, revealing a remarkably low-dimensional linear structure.
The leading SVD basis waveform (SBW) captures a nearly universal temporal structure characterized by the remnant spin, while the second and third SBWs preferentially encode variations associated with the progenitor mass ratio and spins, respectively.
We further demonstrate that linear combinations of at most three SBWs can accurately reconstruct individual post-peak waveforms across a broad range of progenitor parameters.
Finally, as an illustrative application, we perform injection-recovery tests demonstrating that SBW-based models recover the remnant mass and spin more accurately than conventional QNM models with the same number of complex amplitudes when applied to the post-peak part of the strain. 
\end{abstract}

\title{On the universality of the ringdown: the low-dimensional structure of post-peak waveforms from non-precessing binary black hole mergers}
\maketitle

\section{Introduction}
\label{sec:intro}
The LIGO--Virgo--KAGRA (LVK) Collaboration has reported nearly 400 gravitational-wave (GW) signal candidates from compact binary coalescences, the vast majority of which are consistent with binary black hole (BBH) mergers~\cite{LIGOScientific:2018mvr, LIGOScientific:2020ibl, KAGRA:2021vkt, LIGOScientific:2025slb, LIGOScientific:2026wfs}.
The final stage of a BBH merger is the ringdown, during which the newly formed BH settles toward a stationary BH.
The ringdown signal probes the response of the strongly curved spacetime surrounding the remnant BH to perturbations, providing a unique opportunity to test gravity in the strong-field regime (e.g.,~\cite{LIGOScientific:2016lio, LIGOScientific:2020tif, LIGOScientific:2021sio, LIGOScientific:2026wpt, LIGOScientific:2026oim}).
In particular, measurements of multiple BH quasinormal modes (QNMs) enable BH spectroscopy (e.g.,~\cite{Dreyer:2003bv, Gossan:2011ha, Berti:2025hly, LIGOScientific:2025wao}), while independent estimates of the remnant mass and spin, combined with information about the progenitor BHs, can contribute to non-parametric tests of general relativity (GR), such as inspiral--merger--ringdown (IMR) consistency tests~\cite{Ghosh:2016qgn, Ghosh:2017gfp} and tests of the BH area law~\cite{Cabero:2017avf, Isi:2020tac, Correia:2023ipz, LIGOScientific:2025rid, Vangstein:2026osl}.

Ringdown signals are commonly modeled as superpositions of the linear QNMs of the remnant BH.
On the other hand, recent theoretical studies have revealed a richer physical structure of ringdown signals, particularly near the merger.
Beyond linear QNMs and their overtones~\cite{Giesler:2019uxc, Oshita:2021iyn}, nonlinear gravitational interactions give rise to quadratic QNMs~\cite{Cheung:2022rbm, Mitman:2022qdl, Cheung:2023vki, Giesler:2024hcr}, while late-time tails provide additional contributions beyond the QNM spectrum~\cite{DeAmicis:2024eoy, Ma:2024hzq}.
More recently, source-driven contributions associated with the plunge dynamics have also attracted considerable attention~\cite{DeAmicis:2025xuh, Oshita:2025qmn, Kankani:2026byb, Ma:2026qbq, Kuntz:2026xep, Ma:2026hcb, Han:2026cgd, Sun:2026mto, Cheung:2026gfd, Kubota:2026qjh, Weller:2026wjh, Nakamoto:2026rah, Shi:2026ugj, Dyer:2026sox, Laeuger:2026nqk, Kuntz:2026crc}.
The identification and physical interpretation of these various contributions remain subjects of active research.

However, multiple physical contributions do not necessarily imply substantial differences in the overall post-peak waveform shape across progenitor configurations.
This raises a complementary question: to what extent do these waveforms share a common temporal structure?

For example, at a fixed remnant spin, the dimensionless QNM spectrum is identical for all progenitor configurations in GR.
If the post-peak signal consisted solely of QNMs with progenitor-independent relative excitation amplitudes and phases, the peak-aligned and normalized waveforms would be identical regardless of the progenitor parameters.
In this idealized limit, a single waveform shape would suffice to describe the entire waveform family.
In reality, however, the relative QNM excitations (e.g.,~\cite{London:2014cma, London:2018gaq, Cheung:2023vki, Pacilio:2024tdl, MaganaZertuche:2024ajz}) and other contributions, including quadratic QNMs~\cite{Mitman:2022qdl, Cheung:2022rbm, Cheung:2023vki, Giesler:2024hcr} and late-time tails~\cite{DeAmicis:2024eoy,Ma:2024hzq}, generally depend on the progenitor configuration, and it remains unclear how many independent variations in the overall temporal structure arise from this dependence.
This motivates us to investigate whether the full post-peak waveform family nevertheless exhibits an approximately low-dimensional structure, despite the diversity of progenitor configurations and physical contributions.

To address this question, we investigate post-peak waveforms from non-precessing, quasi-circular BBH mergers with different progenitor configurations but identical remnant spins.
After factoring out the overall mass scale, the intrinsic IMR waveform morphology is characterized by the mass ratio $q$ and the dimensionless spin components $\chi_1$ and $\chi_2$ of the progenitor BHs along the orbital angular momentum.
Although fixing the remnant spin leaves only two additional independent progenitor parameters, this does not guarantee that the corresponding waveform family can be accurately represented by the span of a small number of linearly independent basis waveforms.
We therefore employ singular value decomposition (SVD) to determine how many basis waveforms are needed to accurately describe the post-peak waveform family.
The resulting singular-value hierarchy quantifies how well the waveform ensemble can be approximated by a low-dimensional linear subspace, without assuming any particular decomposition into physical contributions.

This paper is organized as follows.
In Sec.~\ref{sec:SVD}, we describe the construction and preprocessing of numerical-relativity surrogate waveforms with identical remnant spins and their decomposition into SVD basis waveforms (SBWs).
In Sec.~\ref{sec:results}, we demonstrate the low-dimensional structure of post-peak waveforms through the singular-value hierarchy and waveform reconstruction using only a few SBWs.
We further examine the temporal structure of the leading SBWs, their relation to QNMs, and the dependence of their expansion coefficients on the progenitor mass ratio and spins.
In Sec.~\ref{sec:GW_data_analysis}, we illustrate an application of SBWs to remnant mass and spin estimation through injection-recovery tests, comparing their performance with conventional QNM models.

\section{Singular value decomposition of post-peak waveforms}
\label{sec:SVD}
In this section, we describe the methods used for preprocessing surrogate waveforms and computing the singular value decomposition over systems with matching remnant spin.
We assess the dependence of the SVD results on the training-grid sampling and time resolution in Appendix~\ref{app:svd_grid}.
Throughout this section and the next, we use geometric units with $G=c=1$.

\subsection{Preliminaries}
\label{subsec:preliminaries}
The GW strain is characterized by two polarization components, $h_+$ and $h_\times$.
For a binary characterized by parameters $\boldsymbol{\theta}$, the complex strain $h=h_+-\iu h_\times$ can be expanded in spin-weight $-2$ spherical harmonics as
\begin{equation}
    h(t,\iota,\phi;\boldsymbol{\theta})
    = \sum_{\ell,m} h_{\ell m}(t;\boldsymbol{\theta})\,{}_{-2}Y_{\ell m}(\iota,\phi)\:,
\end{equation}
where $\iota$ and $\phi$ denote the inclination and azimuthal angles, respectively.
Here, $\ell$ and $m$ are the multipole indices, and $h_{\ell m}(t;\boldsymbol{\theta})$ is the corresponding multipole component of the strain.
In the following, we focus on the individual multipoles $h_{\ell m}(t;\boldsymbol{\theta})$.

\subsection{Training-set construction}
\label{subsec:training_waveforms}
We consider nonprecessing BBH mergers characterized by the intrinsic parameters $\boldsymbol{\theta}=(q,\chi_1,\chi_2)$, where $q=m_1/m_2\geq1$ is the mass ratio and $\chi_1$ and $\chi_2$ are the dimensionless spin components along the orbital angular momentum.
We generate the inspiral-merger-ringdown waveforms $h_{\ell m}(t;\boldsymbol{\theta})$ using the numerical relativity surrogate model \texttt{NRHybSur3dq8\_CCE}~\cite{Yoo:2023spi} and determine the remnant mass $M_{\rm f}$ and spin $\chi_{\rm f}$ using \texttt{NRSur3dq8Remnant}~\cite{Varma:2018mmi}.
Here, $\chi_{\rm f}$ denotes the signed dimensionless remnant spin along the orbital angular momentum axis, which can take negative values when the remnant spin is anti-aligned with this axis.
The waveform surrogate is trained on 102 hybrid waveforms constructed from 89 numerical relativity simulations, with the waveforms extracted at future null infinity using Cauchy-characteristic evolution (CCE) and hybridized with post-Newtonian waveforms for the early inspiral.
The surrogate achieves typical frequency-domain mismatches of order $10^{-5}$ against the hybrid waveforms in cross-validation tests.

For each target remnant spin $\chi_{\rm f}$, we construct a training set by varying the progenitor parameters $\boldsymbol{\theta}$ while keeping $\chi_{\rm f}$ fixed.
Specifically, we consider mass ratios $q\in\{1,2,\dots,8\}$ and secondary spins $\chi_2\in\{-0.8,-0.7,\dots,0.8\}$.
For each pair $(q,\chi_2)$, we determine $\chi_1$ such that the remnant spin matches the target value and discard configurations for which no solution exists within $|\chi_1|\leq0.8$.
This procedure yields up to 136 waveforms for each $\chi_{\rm f}$, sampling a two-dimensional subset of the three-dimensional progenitor parameter space.
We repeat the procedure for target remnant spins from $\chi_{\rm f}=-0.26$ to $0.89$ in steps of $0.01$, covering nearly the full range attainable within the progenitor parameter domain considered here.

\subsection{Waveform preprocessing}
\label{subsec:waveform_preprocessing}
For each multipole $(\ell,m)$ and target remnant spin $\chi_{\rm f}$, we label the training waveforms by $i$, with each $i$ corresponding to a progenitor configuration $\boldsymbol{\theta}_i$.
In the following, we suppress the multipole labels unless needed for clarity.

We align each waveform at its amplitude peak and introduce the dimensionless time
\begin{equation}
    \tau=\frac{t-t_{{\rm peak},i}}{M_{{\rm f},i}}\:,
\end{equation}
where $t_{{\rm peak},i}$ and $M_{{\rm f},i}$ are the peak time and remnant mass of the $i$th waveform, respectively.
We then define the normalized waveform as
\begin{equation}
    \hat h_i(\tau)=\frac{h_i(t_{{\rm peak},i}+M_{{\rm f},i}\tau)}{h_i(t_{{\rm peak},i})}\:.
\end{equation}
This normalization ensures $\hat h_i(0)=1$, removing differences in the overall amplitude and phase.
Since the remnant spin is fixed and time is scaled by the remnant mass, all waveforms in each training set share the same linear and quadratic QNM frequencies, although their excitation amplitudes may vary across progenitor configurations.

The surrogate waveforms are initially evaluated with a time step of $10^{-3}M$, where $M=m_1+m_2$ is the initial total mass.
After rescaling time by the remnant mass as defined above, the post-peak waveforms are interpolated onto a common grid covering $0\leq\tau\leq80$ with $\Delta\tau=0.01$, corresponding to $N=8001$ points.

\subsection{Singular value decomposition}
\label{subsec:svd}
We arrange the normalized waveforms $\hat h_i(\tau)$ into a matrix $H\in\mathbb{C}^{N_{\rm train}\times N}$ as
\begin{equation}
    H_{ij}=\hat h_i(\tau_j)\:,
\end{equation}
where $N_{\rm train}$ is the number of training waveforms and $N$ is the number of time samples.
We perform the singular value decomposition (SVD)
\begin{equation}
    H=U\Sigma V^\dagger\:,
\end{equation}
where $\Sigma$ contains the singular values $\sigma_1\geq\sigma_2\geq\cdots\geq0$, and $U$ and $V$ contain the left and right singular vectors, respectively.

We define the SVD basis waveforms (SBWs) as
\begin{equation}
    w_k(\tau_j)=(V^\dagger)_{kj}\:.
\end{equation}
These basis waveforms are orthonormal under the discrete inner product $\langle a,b\rangle\equiv\sum_j a^*(\tau_j)b(\tau_j)$.
In contrast, individual QNM waveforms are generally not orthogonal under this inner product.\footnote{An approach employing a QNM model orthonormalized with respect to a noise-weighted inner product has been developed for GW data analysis~\cite{Morisaki:2025gyu, Suzuki:2026tir, Suzuki:inprep}.
In contrast, the SBWs are constructed directly from the training waveforms without imposing an explicit QNM functional form.}

Defining the complex expansion coefficients $c_{ik}\equiv\sigma_k U_{ik}$, each training waveform can be reconstructed as
\begin{equation}
    \hat h_i(\tau_j)=\sum_k c_{ik}w_k(\tau_j)\:.
\end{equation}
This reconstruction is exact when all singular components are included.
By the optimality of the SVD, the minimum total squared reconstruction error of the training set using the first $K$ SBWs is given by
\begin{equation}
    \min_{\{a_{ik}\}}
    \sum_{i,j}
    \left|
    \hat h_i(\tau_j)
    -\sum_{k=1}^{K}a_{ik}w_k(\tau_j)
    \right|^2
    =
    \sum_{k>K}\sigma_k^2\:.
\end{equation}
This error arises from truncating the SBW expansion rather than from numerical inaccuracies in the SVD.
It is also distinct from the mismatch which will be introduced and evaluated in Sec.~\ref{subsec:validation}, which includes an optimization over the time offset and time scaling.

\section{Results}
\label{sec:results}
In this section, we investigate the low-dimensional structure of post-peak waveforms using the SBWs constructed at fixed remnant spins.
We first examine the singular-value hierarchy and assess how accurately a small number of SBWs can reconstruct individual waveforms.
We then explore the temporal structure and QNM content of the leading SBWs, followed by the dependence of their expansion coefficients on the progenitor parameters.

\subsection{Low-dimensionality of the post-peak waveform space}
\label{subsec:SV_hierarchy}

\begin{figure}
    \centering
    \includegraphics[width=0.99\linewidth]{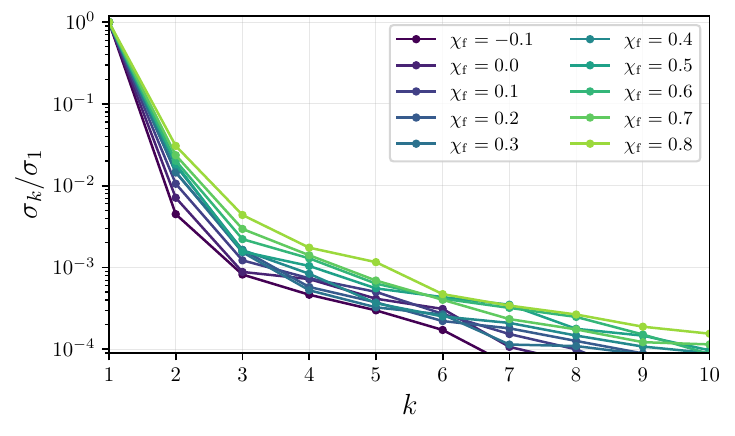}
    \caption{
    Ratios of the singular values to the leading singular value, $\sigma_k/\sigma_1$, as functions of $k$ for the $(\ell,m)=(2,2)$ mode.
    Different curves correspond to different fixed remnant spins $\chi_{\rm f}$.
    }
    \label{fig:singular_values}
\end{figure}

\begin{figure}
    \centering
    \includegraphics[width=0.99\linewidth]{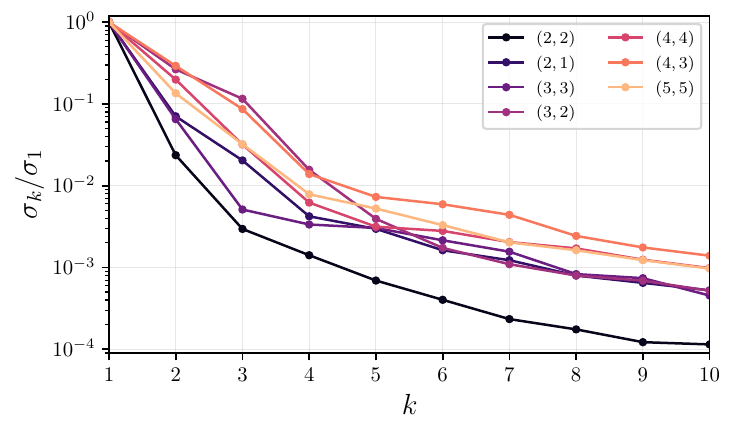}
    \caption{
    Ratios of the singular values to the leading singular value, $\sigma_k/\sigma_1$, for different $(\ell,m)$ modes at $\chi_{\rm f}=0.7$.
    The SVD is performed for each mode, with its singular values normalized by the corresponding $\sigma_1$.
    }
    \label{fig:singular_values_higher_modes}
\end{figure}

We first investigate the singular-value hierarchy of the dominant $(\ell,m)=(2,2)$ mode for different remnant spins.
Figure~\ref{fig:singular_values} shows that the singular values decrease rapidly with increasing $k$ for all remnant spins considered, indicating that the post-peak waveform ensemble is dominated by a small number of SBWs.
The decrease is generally slower for larger $\chi_{\rm f}$, suggesting that higher-order SBWs become relatively more important as the remnant spin increases.
Overall, the pronounced hierarchy persists across the range of remnant spins considered.

Fixing the remnant spin reduces the number of independent progenitor parameters from three to two. 
However, this reduction does not necessarily imply that the resulting waveforms share a common temporal structure or can be accurately represented by a small number of basis waveforms. 
The pronounced singular-value hierarchy therefore reveals a nontrivial property: despite variations in the remaining progenitor parameters, the post-peak waveforms share a nearly universal temporal structure that can be well approximated by a remarkably low-dimensional linear subspace.

We next compare the singular-value hierarchies across different $(\ell,m)$ modes at a fixed remnant spin $\chi_{\rm f}=0.7$.
Figure~\ref{fig:singular_values_higher_modes} shows that the $(2,2)$ mode exhibits the most pronounced singular-value hierarchy, with the smallest singular-value ratios for $k\geq3$ among the modes considered.
This indicates that the $(2,2)$ mode exhibits the strongest universality in its post-peak waveform structure, with a smaller contribution from progenitor-dependent variations than in the other multipoles.
The pronounced hierarchies observed in the other multipoles further suggest that such universality extends beyond the dominant mode.

\subsection{Validation of the universality through waveform reconstruction}
\label{subsec:validation}

\begin{figure*}
    \centering
    \includegraphics[width=0.99\linewidth]{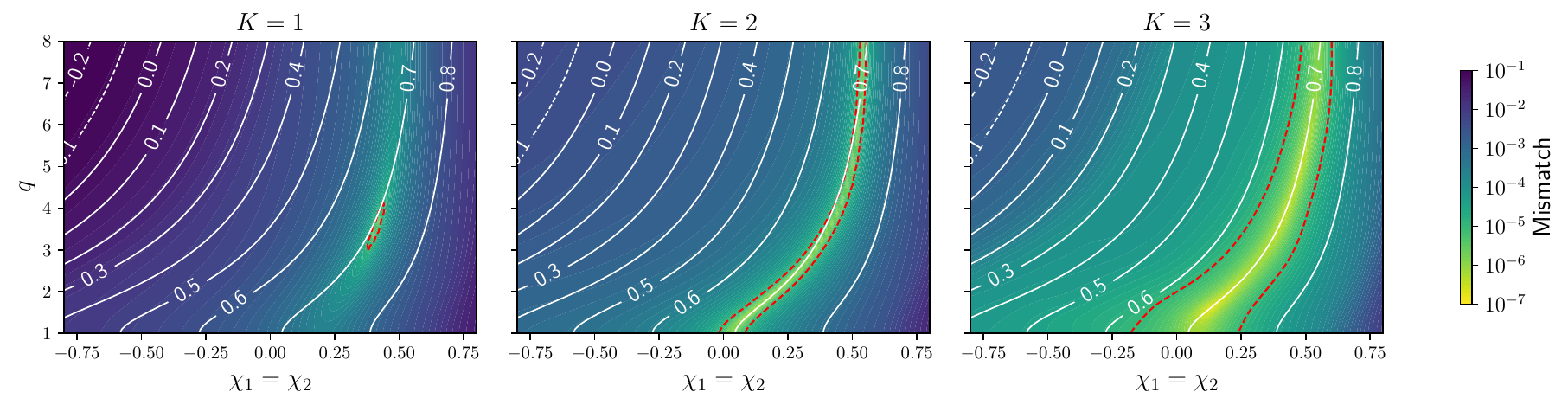}
    \caption{
    Mismatch between individual $(\ell,m)=(2,2)$ post-peak waveforms and their reconstructions using SBWs constructed at a fixed remnant spin $\chi_{\rm f}=0.7$.
    The left, middle, and right panels show the results using the first one, two, and three SBWs, respectively.
    The mismatch is evaluated over the mass ratio $q$ and equal-spin configurations $\chi_1=\chi_2$, after optimizing the complex SBW coefficients, time offset, and time scaling.
    White contours indicate the remnant spin of the reference waveforms, while the red dashed curves indicate a mismatch of $10^{-5}$, shown as an illustrative reference motivated by the surrogate modeling errors~\cite{Yoo:2023spi}.
    }
    \label{fig:sbw_mismatch}
\end{figure*}

The pronounced singular-value hierarchy found in the previous subsection suggests that a small number of SBWs can capture the dominant structure of post-peak waveforms at a fixed remnant spin.
We now test this expectation by examining how accurately truncated SBW expansions can reconstruct individual waveforms generated by \texttt{NRHybSur3dq8\_CCE}.
We focus on the dominant $(\ell,m)=(2,2)$ mode, using SBWs constructed at $\chi_{\rm f}=0.7$, and evaluate their reconstruction accuracy across different progenitor configurations and remnant spins.

For each reference waveform, we use the peak-normalized waveform $\hat h^{\rm ref}(\tau)$ defined in Sec.~\ref{subsec:waveform_preprocessing}, with the time coordinate scaled by the corresponding remnant mass $M_{\rm f}^{\rm ref}$.
We introduce a time-transformed waveform
\begin{equation}
    h_{\tau_{\rm off},s}(\tau)
    =
    \hat h^{\rm ref}\left(
    \tau_{\rm off}+\frac{sM}{M_{\rm f}^{\rm ref}}\tau
    \right)\:,
\end{equation}
where $\tau_{\rm off}$ is the dimensionless time offset, $s$ is the dimensionless time-scaling factor, and $M$ is the total mass of the reference binary.
The time offset corresponds to a shift of $M_{\rm f}^{\rm ref}\tau_{\rm off}$ in the original time coordinate, while the time scaling corresponds to an effective rescaling of the mass.
These transformations allow for uncertainty in the timing of the merger-to-ringdown transition relative to the amplitude peak and differences in the characteristic timescales between the reference waveform and the SBWs.
In particular, the time rescaling allows for variability in how quickly the system's mass approaches $M_{\rm f}$, which is expected to provide the primary time scale in the post-peak evolution.
The original peak-aligned waveform is recovered for $\tau_{\rm off}=0$ and $s=M_{\rm f}^{\rm ref}/M$.

We reconstruct the transformed waveform using the first $K$ SBWs as
\begin{equation}
    h_{\rm SBW}^{(K)}(\tau)
    =
    \sum_{k=1}^{K}\tilde a_k
    \frac{\sigma_k w_k(\tau)}
    {\sigma_1w_1(0)}\:,
\end{equation}
where, unlike the expansion coefficients $c_{ik}$ determined by the SVD of the training set, the complex coefficients $\tilde a_k$ are independently fitted to each reference waveform by minimizing the squared residual for each choice of $\tau_{\rm off}$ and $s$.\footnote{
We impose $|\tilde a_k|\leq100$ to prevent excessively large coefficients.
This bound is inactive for $K=1$ and becomes active for $K=2,3$ only for configurations far from the target remnant-spin contour.
}

We quantify the reconstruction accuracy using the mismatch
\begin{equation}
    \mathcal{M}_K
    =
    1-
    \max_{\tau_{\rm off},s}
    \frac{|\langle h_{\tau_{\rm off},s},h_{\rm SBW}^{(K)}\rangle|}
    {\sqrt{
    \langle h_{\tau_{\rm off},s},h_{\tau_{\rm off},s}\rangle
    \langle h_{\rm SBW}^{(K)},h_{\rm SBW}^{(K)}\rangle
    }}\:,
\end{equation}
where the inner product is evaluated with uniform weighting over $0\leq\tau\leq80$, with a time step of $\Delta\tau=0.01$.
The optimization is performed over $-10M/M_{\rm f}^{\rm ref}\leq\tau_{\rm off}\leq10M/M_{\rm f}^{\rm ref}$ and $0.8\leq s\leq1.2$ using the Nelder--Mead method~\cite{Nelder:1965} implemented in \texttt{SciPy}~\cite{Virtanen:2019joe}, with multiple initial points to reduce the risk of convergence to local minima.
We evaluate the reconstruction on a $71\times81$ grid of equal-spin configurations spanning $1\leq q\leq8$ and $-0.8\leq\chi_1=\chi_2\leq0.8$.

Figure~\ref{fig:sbw_mismatch} shows the resulting mismatches for $K=1,2,3$ at a target remnant spin $\chi_{\rm f}=0.7$.
The red dashed contours indicate a mismatch of $10^{-5}$, which serves as an approximate reference for the intrinsic modeling errors of the surrogate model~\cite{Yoo:2023spi}.
Near the target remnant spin, even the leading SBW achieves a small mismatch across different progenitor configurations.
Including additional SBWs progressively expands the region of small mismatch, with only two SBWs achieving mismatches below the reference level of $10^{-5}$ over a broad range of progenitor configurations.
These results demonstrate that a few SBWs can broadly and accurately reconstruct individual post-peak waveforms, supporting the universality inferred from the singular-value hierarchy.

Interestingly, accurate reconstructions also extend to configurations with remnant spins different from the target value, particularly when additional SBWs are included.
This suggests that the low-dimensional basis has some flexibility beyond the fixed-remnant-spin waveform ensemble used for its construction.
For configurations near the target remnant spin, the optimal time offsets and scaling factors lie well within the adopted search ranges.
For configurations farther from the target, the optimization can reach the parameter bounds, so the resulting mismatches may depend on the chosen search ranges.
Similar results for other target remnant spins are presented in Appendix~\ref{app:sbw_reconstruction}.

\subsection{Structure of the leading singular basis waveforms}
\label{subsec:sbw_structure}

\subsubsection{Morphology of SBWs}
\begin{figure*}
    \centering
    \includegraphics[width=0.9\linewidth]{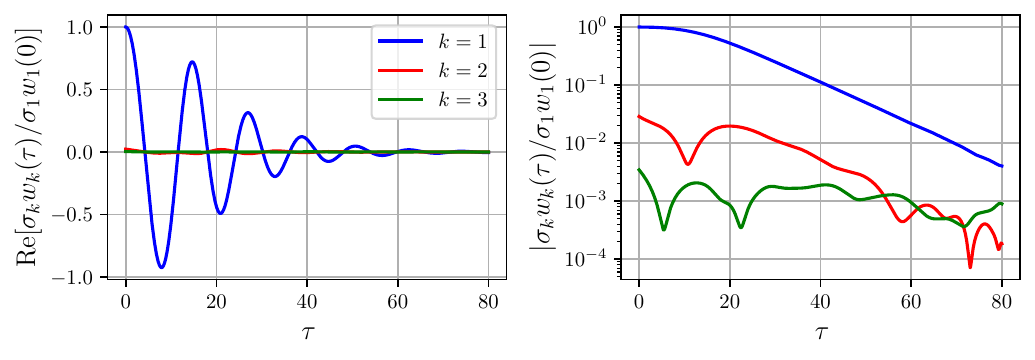}
    \caption{
    The first three SBWs weighted by their singular values for $(\ell,m)=(2,2)$ and a fixed remnant spin $\chi_{\rm f}=0.7$.
    The left and right panels show the real parts and absolute values of $\sigma_k w_k(\tau)/[\sigma_1 w_1(0)]$, respectively.
    This common normalization sets the leading component to unity at $\tau=0$ while preserving the relative singular-value weighting.
    }
    \label{fig:svds_chi_f_0p7}
\end{figure*}

\begin{figure}
    \centering
    \includegraphics[width=0.99\linewidth]{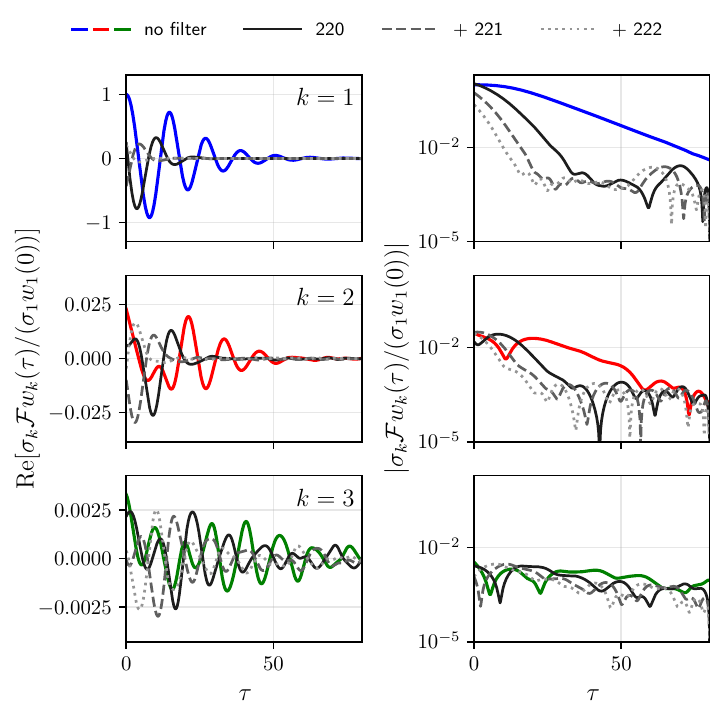}
    \caption{
    QNM filtering of the first three SBWs for $(\ell,m)=(2,2)$ and a fixed remnant spin $\chi_{\rm f}=0.7$.
    The top, middle, and bottom rows correspond to the first, second, and third SBWs, respectively.
    The left and right panels show the real parts and absolute values of the filtered waveforms, respectively, with the relative singular-value weighting and common normalization by $\sigma_1w_1(0)$ preserved.
    Colored curves show the unfiltered SBWs, while black solid, dashed, and dotted curves show the results after successively applying QNM filters corresponding to the $(2,2,0)$, $(2,2,1)$, and $(2,2,2)$ QNMs.
    }
    \label{fig:sbw123_qnm_filter}
\end{figure}

We examine the temporal structure of the leading SBWs to investigate the physical origin of the observed universality.
Figure~\ref{fig:svds_chi_f_0p7} shows the first three SBWs for the dominant $(\ell,m)=(2,2)$ mode at a fixed remnant spin $\chi_{\rm f}=0.7$, weighted by their singular values and normalized by the leading component at $\tau=0$.

The leading SBW dominates in amplitude and exhibits regular damped oscillations with a smoothly decaying envelope. 
After $\tau\approx20$, the decay is consistent with that of the $(2,2,0)$ QNM; the gradual increase of the decay rate while $\tau\lesssim20$ may be related to the dynamical excitation of the mode as described in Ref.~\cite{Weller:2026wjh}.
In contrast, the second and third SBWs are significantly suppressed and exhibit more complicated temporal structures, including nonmonotonic amplitude variations.
These features suggest that post-peak waveforms with the same remnant spin share a nearly universal temporal structure dominated by the leading SBW, with subleading SBWs describing variations around it.
Figure~\ref{fig:sbw_morphology_chif_0.700_all_modes} in Appendix~\ref{app:sbw_structure} shows the results for other multipole modes.

\subsubsection{QNM content of SBWs}
Since the remnant spin is fixed, all training waveforms share the same dimensionless Kerr QNM spectrum, although their relative excitation amplitudes and phases can depend on the progenitor parameters.
To investigate the QNM content of the SBWs, we employ the rational QNM filters introduced in Refs.~\cite{Ma:2022wpv, Ma:2023cwe}.
The filter associated with a QNM frequency $\omega_{\ell mn}$ is defined in the frequency domain as
\begin{equation}
    \mathcal{F}_{\ell mn}(\omega)
    =
    \frac{\omega-\omega_{\ell mn}}
    {\omega-\omega_{\ell mn}^*}\:,
\end{equation}
where the frequencies are expressed in units of the inverse remnant mass.
We successively apply the filters corresponding to the $(2,2,0)$, $(2,2,1)$, and $(2,2,2)$ QNMs in the time domain over the same interval as the SVD, $0\leq\tau\leq80$.
For the filtering, each SBW is extrapolated beyond $\tau=80$ using the least-damped $(2,2,0)$ QNM, with its complex amplitude matched at the boundary.
We have verified that the early-time filtering results ($\tau\lesssim50$) and the qualitative conclusions are insensitive to this extrapolation prescription by comparing them with zero padding.

Figure~\ref{fig:sbw123_qnm_filter} shows the first three SBWs after successively applying the QNM filters.
For the leading SBW, removing the fundamental $(2,2,0)$ QNM substantially suppresses the late-time oscillations, while removing the overtones further reduces the residual at earlier times.
The second SBW is less strongly affected by the fundamental-mode filter, with more pronounced suppression occurring when the overtone filters are included.
In contrast, the third SBW retains most of its amplitude even after removing the first three QNMs.
However, since the third SBW is associated with a much smaller singular value, its detailed structure may be affected by the finite accuracy of the surrogate model, limiting a definitive physical interpretation of the residual.
These results suggest that the SBWs do not simply correspond to individual QNMs but instead capture combinations of QNM contributions and other features of the post-peak waveform.
In Appendix~\ref{app:sbw_structure}, we show the results for other multipole modes in Figs~\ref{fig:sbw1_qnm_filter_chif_0.700_all_modes}--\ref{fig:sbw3_qnm_filter_chif_0.700_all_modes}.

\subsection{Progenitor dependence within the low-dimensional space}
\label{subsec:coefficients}
To understand how the progenitor parameters affect the contributions of the higher-order SBWs, we examine their expansion coefficients $c_{ik}=\sigma_k U_{ik}$.
We introduce the normalized coefficient ratios
\begin{equation}
    R_{ik}
    =
    \frac{|c_{ik}|/|c_{i1}|}{\sigma_k/\sigma_1}
    =
    \frac{|U_{ik}|}{|U_{i1}|}\:.
\end{equation}
Since the SBWs are orthonormal, $|c_{ik}|/|c_{i1}|$ measures the relative contribution of the $k$th SBW to the $i$th waveform.
By factoring out the overall singular-value hierarchy, $R_{ik}$ highlights the dependence of the relative expansion coefficients on the progenitor parameters.

\begin{figure}
    \centering
    \includegraphics[width=0.9\linewidth]{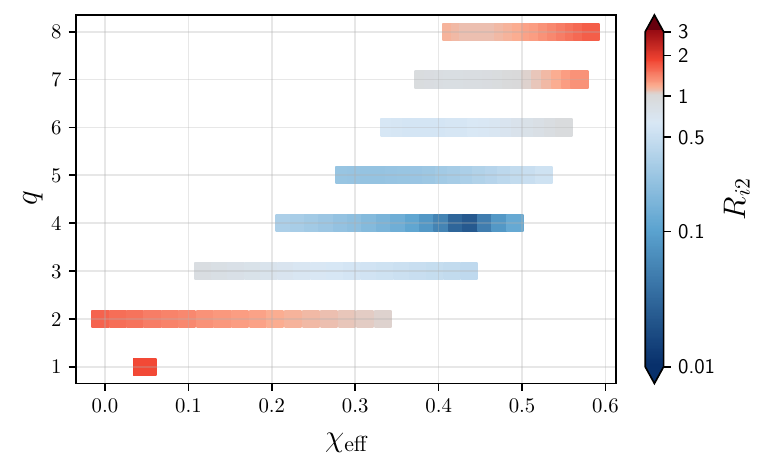}
    \includegraphics[width=0.9\linewidth]{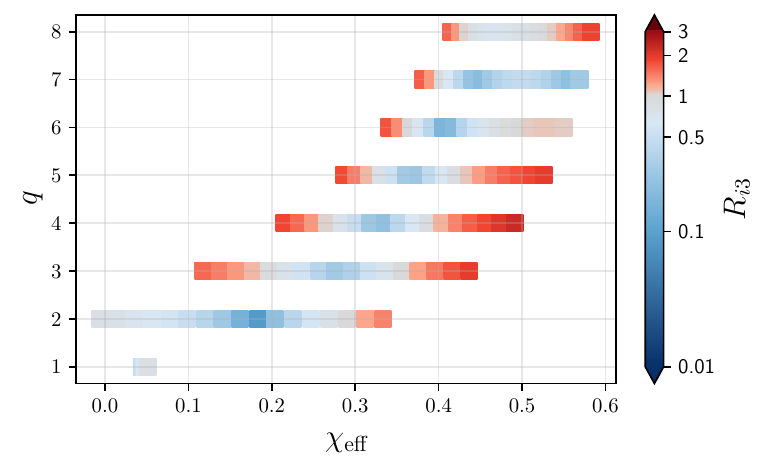}
    \caption{
    Dependence of the normalized SBW expansion coefficients on the progenitor parameters for the $(\ell,m)=(2,2)$ mode at a fixed remnant spin $\chi_{\rm f}=0.7$.
    The upper and lower panels show $R_{i2}$ and $R_{i3}$, respectively, in the $(\chi_{\rm eff},q)$ plane.
    Only configurations included in the training set are shown.
    }
    \label{fig:sbw_coefficients}
\end{figure}

We consider the dominant $(\ell,m)=(2,2)$ mode at a fixed remnant spin $\chi_{\rm f}=0.7$ as a representative example.
Fixing the remnant spin reduces the three-dimensional progenitor parameter space $\boldsymbol{\theta}=(q,\chi_1,\chi_2)$ to a two-dimensional subspace, which we characterize by the mass ratio $q$ and the effective spin $\chi_{\rm eff}=(q\chi_1+\chi_2)/(1+q)$.
Figure~\ref{fig:sbw_coefficients} shows the dependence of $R_{i2}$ and $R_{i3}$ on these parameters.
The second SBW exhibits a strong mass-ratio dependence, with $R_{i2}$ suppressed around $q\simeq4$--$5$ and enhanced toward smaller and larger mass ratios.
In contrast, the third SBW shows a more pronounced dependence on $\chi_{\rm eff}$ even at a fixed mass ratio.

While the first SBW captures a nearly universal waveform structure characterized by the remnant spin, the second and third SBWs preferentially encode mass-ratio- and spin-dependent variations, respectively.
Remarkably, this distinction emerges even though the SVD is performed without using information about the progenitor parameters.
The contrasting coefficient patterns suggest that mass-ratio- and spin-dependent variations are preferentially represented along different orthogonal directions in the low-dimensional waveform space.

As shown in Figs.~\ref{fig:sbw_coefficients_remnant_spins} and \ref{fig:sbw_coefficients_multipoles} in Appendix~\ref{app:coefficients}, this approximate separation of mass-ratio and spin dependence persists for the $(2,2)$ mode across different remnant spins, whereas the more complicated parameter dependence of higher multipoles makes such an interpretation less straightforward.

\section{Application to GW data analysis}
\label{sec:GW_data_analysis}
As an application of the low-dimensional waveform representation, we investigate whether SBWs can be used to estimate the remnant BH mass and spin independently from the post-peak GW signal.
We compare SBW-based waveform models with conventional QNM models containing the same number of independent complex amplitudes.
While the validity of a QNM model depends on the choice of the ringdown starting time, the SBW models are constructed directly from post-peak waveforms and can therefore be applied from the amplitude peak by construction.\footnote{
Independent estimation of the remnant mass and spin from post-peak signals has also been explored using NR-calibrated waveform models, such as \texttt{TEOBPM}, which can describe the signal from the amplitude peak~\cite{Damour:2014yha, DelPozzo:2016kmd, Gennari:2023gmx}.
Unlike these models, which explicitly incorporate QNM time dependence supplemented by NR-calibrated corrections, the SBW models are constructed directly from post-peak waveforms without imposing an explicit QNM-based functional form.}

We perform zero-noise injection-recovery tests using the LIGO Hanford (H1) and Livingston (L1) detectors, varying the intrinsic binary parameters while fixing the sky location, polarization angle, and geocentric peak time to the reference values adopted in the GW250114 ringdown analysis~\cite{LIGOScientific:2025rid}.
The inclination is set to the reported median viewing angle, while the reference phase is fixed to zero.
We restrict the analysis to the dominant $(\ell,m)=(2,\pm2)$ modes, leaving the extension to higher multipoles, which requires accounting for differences in their amplitude-peak times, for future work.

We first describe the waveform models and Bayesian inference setup, followed by the injection configurations and parameter-estimation results.
Motivated by the GW250114 ringdown analysis~\cite{LIGOScientific:2025wao}, we also perform analyses starting at $6t_{M_{\rm f}^{\rm inj}}$ after the amplitude peak to provide a comparison under conditions more favorable to QNM models.
Here, $t_{M_{\rm f}^{\rm inj}}\equiv GM_{\rm f}^{\rm inj}/c^3$ is the characteristic time scale of the injected remnant mass.
The results of the time-delayed inference are presented in Appendix~\ref{app:injection_recovery}.

\subsection{Analysis setup}
\label{subsec:inj_setup}
We first describe the detector response and waveform models, followed by the Bayesian inference procedure.

\subsubsection{Detector response}
\label{subsubsec:detector_response}

The strain measured by detector $I$ is given by
\begin{equation}
    h_I(t)=F_+^I h_+(t)+F_\times^I h_\times(t)\:,
\end{equation}
where $F_+^I$ and $F_\times^I$ are the detector antenna pattern functions.
We adopt the fixed source parameters and detector antenna patterns summarized in Table~\ref{tb:source_parameters}.
The sky location, polarization angle, and geocentric peak time are taken from the reference values adopted in the LVK ringdown analysis of GW250114~\cite{LIGOScientific:2025rid}.
The geocentric peak time is assigned to the amplitude peak of the injected $(2,2)$ mode.
The inclination is set to the median viewing angle reported in the same study, while the reference phase is fixed to zero.
The detector antenna patterns and arrival-time delays relative to the geocenter are calculated at this peak time using \texttt{bilby}~\cite{Ashton:2018jfp} and held fixed throughout the analysis.

\begin{table}[t]
    \centering
    \caption{
    Fixed source parameters and detector antenna patterns adopted for the injection-recovery tests.
    }
    \label{tb:source_parameters}
    \setlength{\tabcolsep}{8pt}
    \renewcommand{\arraystretch}{1.2}
    \begin{tabular}{lcc}
        \hline\hline
        Quantity & Symbol & Value \\
        \hline
        Right ascension & $\alpha$ & $2.333\,\mathrm{rad}$ \\
        Declination & $\delta$ & $0.190\,\mathrm{rad}$ \\
        Polarization angle & $\psi$ & $1.329\,\mathrm{rad}$ \\
        Inclination & $\iota$ & $0.78\,\mathrm{rad}$ \\
        Reference phase & $\phi_{\rm ref}$ & $0$ \\
        Geocentric peak time & $t_{\rm peak}$ & $1420878141.235932\,\mathrm{s}$ \\
        \hline
        H1 antenna pattern & $F_+^{\rm H1}$ & $0.702$ \\
                           & $F_\times^{\rm H1}$ & $-0.406$ \\
        L1 antenna pattern & $F_+^{\rm L1}$ & $-0.865$ \\
                           & $F_\times^{\rm L1}$ & $0.293$ \\
        \hline\hline
    \end{tabular}
\end{table}

\subsubsection{Waveform models}
\label{subsubsec:waveform_models}
We compare SBW and QNM waveform models with the same number of independent complex amplitudes.
The SBW model is defined as
\begin{equation}
    h_{22,K}^{\rm SBW}(t;M_{\rm f},\chi_{\rm f},\{A_k\})
    =\sum_{k=1}^{K} A_k \hat w_k(\tau;\chi_{\rm f})\:,
\end{equation}
while the QNM model is given by
\begin{equation}
    h_{22,K}^{\rm QNM}(t;M_{\rm f},\chi_{\rm f},\{B_n\})
    =\sum_{n=0}^{K-1} B_n
    \e^{-\iu\omega_{22n}(M_{\rm f},\chi_{\rm f})(t-t_{\rm start})}\:,
\end{equation}
where $\tau=(t-t_{\rm peak})/t_{M_{\rm f}}$, with $t_{M_{\rm f}}=GM_{\rm f}/c^3$, and $t_{\rm start}$ denotes the analysis starting time.
Here, $\omega_{22n}$ is the complex Kerr QNM frequency for the $n$th overtone, computed using the \texttt{qnm} package~\cite{Stein:2019mop}.
The normalized SBWs are defined as
\begin{equation}
    \hat w_k(\tau;\chi_{\rm f})
    =
    \frac{w_k(\tau;\chi_{\rm f})}
    {w_1(\tau_0;\chi_{\rm f})}\:,
\end{equation}
where $\tau_0=(t_{\rm start}-t_{\rm peak})/t_{M_{\rm f}}$.
This common normalization preserves the relative norms of the SBWs and sets $\hat w_1(\tau_0;\chi_{\rm f})=1$.
The complex amplitudes $A_k$ and $B_n$ are independent free parameters, each specified by an amplitude and phase.
We consider $K=1,2,3$, corresponding to the first one, two, and three SBWs and the QNM combinations $220$, $220+221$, and $220+221+222$, respectively.

For the SBW templates, we construct the basis waveforms on a remnant-spin grid of $\chi_{\rm f}\in[-0.26,0.89]$ with a spacing of $0.01$, following the SVD procedure described above.
The SBWs are tabulated over $0\leq\tau\leq80$ with $\Delta\tau=0.01$.
To ensure smooth interpolation in $\chi_{\rm f}$, we align the arbitrary phases of the higher SBWs ($k\geq2$) between neighboring spins and perform linear interpolation in both $\tau$ and $\chi_{\rm f}$.
The SBWs are set to zero beyond $\tau=80$.\footnote{
We verified that extending the SBWs beyond $\tau=80$ using the fundamental $(2,2,0)$ QNM instead changes the posterior medians of $M_{\rm f}$ by at most $0.04\,M_\odot$ for $K\leq2$ and $0.27\,M_\odot$ for $K=3$.
The largest differences occur in the low-mass tails of the $K=3$ posteriors.
}

For both models, the $(2,-2)$ mode is constructed using the symmetry $h_{2,-2}=h_{22}^*$, and the resulting polarizations are projected onto the H1 and L1 detectors using the fixed source parameters and detector responses described above.
The complex amplitudes are shared between the two detectors, while their antenna patterns and arrival-time delays are accounted for separately.
The amplitude peak time is assumed to be known, and the analysis starts at the arrival of the peak at each detector.

\subsubsection{Bayesian inference}
\label{subsubsec:bayesian_inference}

We infer the remnant mass $M_{\rm f}$, spin $\chi_{\rm f}$, and complex amplitudes $\boldsymbol a$, where $\boldsymbol a=\{A_k\}_{k=1}^{K}$ for the SBW model and $\boldsymbol a=\{B_n\}_{n=0}^{K-1}$ for the QNM model.
The posterior distribution of $\boldsymbol\lambda=(M_{\rm f},\chi_{\rm f},\boldsymbol a)$ is given by
\begin{equation}
    p(\boldsymbol\lambda|\boldsymbol d)
    =\frac{\pi(\boldsymbol\lambda)\mathcal{L}(\boldsymbol d|\boldsymbol\lambda)}
    {\mathcal{Z}}\:,
\end{equation}
where $\boldsymbol d$ denotes the network data, $\pi(\boldsymbol\lambda)$ is the prior distribution, $\mathcal{L}$ is the likelihood, and $\mathcal{Z}$ is the Bayesian evidence.

Assuming stationary Gaussian noise that is independent between detectors, the network log-likelihood is
\begin{equation}
    \ln\mathcal{L}(\boldsymbol d|\boldsymbol\lambda)
    =-\frac{1}{2}
    \sum_{I\in\{\mathrm{H1},\mathrm{L1}\}}
    (\boldsymbol d_I-\boldsymbol h_I)^{\mathsf T}
    C_I^{-1}
    (\boldsymbol d_I-\boldsymbol h_I)
    +\mathrm{const.}\:,
\end{equation}
where $\boldsymbol d_I$ and $\boldsymbol h_I$ are the data and template strain vectors for detector $I$, respectively.

The noise covariance matrix $C_I$ is constructed from the autocorrelation function $R_I$ as
\begin{equation}
    (C_I)_{ij}=R_I(|t_i-t_j|)\:,
\end{equation}
where
\begin{equation}
    R_I(\Delta t)
    =
    \int_0^{f_{\rm s}/2}
    S_I(f)\cos(2\pi f\Delta t)\,\mathrm{d}f\:,
\end{equation}
with $S_I(f)$ denoting the one-sided noise power spectral density (PSD) and $f_{\rm s}$ the sampling frequency.
For both detectors, we adopt the Advanced LIGO O4 sensitivity curve (\texttt{aLIGO\_O4\_high\_asd.txt})~\cite{LVK:2022NoiseCurves} provided with \texttt{bilby}, setting the PSD below $20\,\mathrm{Hz}$ to its value at $20\,\mathrm{Hz}$.
The data are sampled at $f_{\rm s}=4096\,\mathrm{Hz}$, and the analysis in each detector starts at the arrival of the injected amplitude peak and extends to $80t_{M_{\rm f}^{\rm inj}}$ afterward, where $t_{M_{\rm f}^{\rm inj}}=GM_{\rm f}^{\rm inj}/c^3$.\footnote{
The present analysis uses a relatively short segment to investigate waveform-modeling effects in zero-noise injections.
For real detector data, longer segments may be required to account for temporal correlations in colored noise, including correlations with data after the ringdown signal has decayed~\cite{Siegel:2024jqd}.
}
We consider zero-noise injections, $\boldsymbol d_I=\boldsymbol h_I^{\rm inj}$, to isolate waveform-modeling effects from fluctuations due to individual noise realizations.

We impose uniform priors on the remnant parameters and on the magnitude and phase of each complex amplitude $a_j$:
\begin{equation}
\begin{split}
    M_{\rm f}/M_\odot &\in [20,100]\:,\\
    \chi_{\rm f} &\in [-0.26,0.89]\:,\\
    |a_j| &\in [0,5\times10^{-20}]\:,\\
    \arg(a_j) &\in [0,2\pi)\:.
\end{split}
\end{equation}
We evaluate the marginalized posterior for $\boldsymbol\theta=(M_{\rm f},\chi_{\rm f})$ on a uniform grid, using the fact that the likelihood is Gaussian in the real and imaginary parts of the complex amplitudes.
We integrate the Gaussian analytically and use importance sampling to account for the amplitude priors.
We also check the results using the nested sampler \texttt{dynesty}~\cite{Speagle_2020} and find agreement within the run-to-run variation of the sampler.

\subsection{Injection configurations}
\label{subsec:injection_configs}
We generate injection signals using the $(\ell,m)=(2,\pm2)$ modes of \texttt{NRHybSur3dq8\_CCE}.
We consider mass ratios $q=1.5,3.5,6.5$ and target remnant spins $\chi_{\rm f}=0,0.2,0.4,0.6,0.7,0.8$.
For each pair $(q,\chi_{\rm f})$, we derive the equal component spins $\chi_1=\chi_2$ using \texttt{NRSur3dq8Remnant}.
Configurations for which the target remnant spin cannot be achieved within $|\chi_1|=|\chi_2|\leq0.8$ are excluded.
The configurations are summarized in Table~\ref{tb:injection_configs}.
Since the SVD training set uses integer mass ratios $q=1,\ldots,8$, none of the injection configurations are included in the training set.

For all injections, we fix the detector-frame remnant mass to $M_{\rm f}=70\,M_\odot$ and adjust the overall signal amplitude to obtain an optimal post-peak network signal-to-noise ratio of $\rho_{\rm net}=40$.
The same detector noise power spectral density is used for all configurations.

\begin{table}[t]
    \centering
    \caption{
    Injection configurations used in the parameter-estimation analysis.
    Each entry gives the equal component spin $\chi_1=\chi_2$ required to obtain the target remnant spin $\chi_{\rm f}$ for a given mass ratio $q$.
    Dashes indicate configurations for which the target remnant spin cannot be achieved within $|\chi_1|=|\chi_2|\leq0.8$.
    All injections have a detector-frame remnant mass of $70\,M_\odot$ and an optimal post-peak network SNR of 40.
    }
    \label{tb:injection_configs}
    \setlength{\tabcolsep}{9pt}
    \renewcommand{\arraystretch}{1.2}
    \begin{tabular}{cccc}
        \hline\hline
        $\chi_{\rm f}\backslash q$
        & $1.5$ & $3.5$ & $6.5$ \\
        \hline
        $0.0$ & --       & --       & $-0.520$ \\
        $0.2$ & --       & $-0.580$ & $-0.228$ \\
        $0.4$ & $-0.755$ & $-0.202$ & $+0.069$ \\
        $0.6$ & $-0.190$ & $+0.189$ & $+0.372$ \\
        $0.7$ & $+0.109$ & $+0.391$ & $+0.526$ \\
        $0.8$ & $+0.427$ & $+0.600$ & $+0.685$ \\
        \hline\hline
    \end{tabular}
\end{table}

\subsection{Results}
\label{subsec:inj_results}

\begin{figure*}
    \centering
    \includegraphics[width=0.95\linewidth]{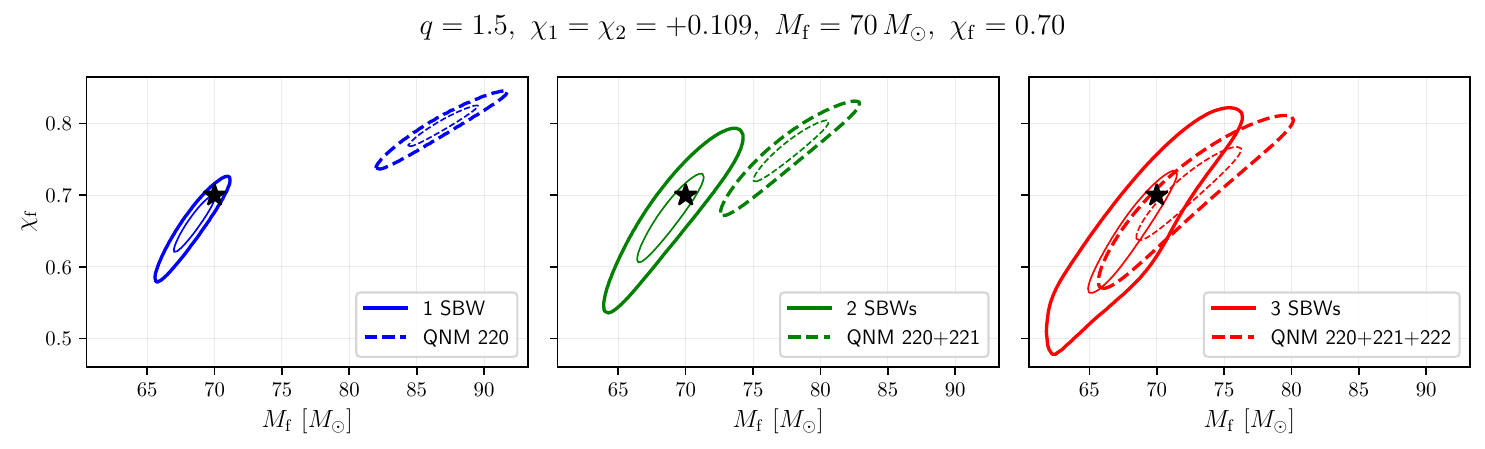}
    \caption{
    Joint marginalized posterior distributions of the remnant mass $M_{\rm f}$ and spin $\chi_{\rm f}$ for an injection with $q=1.5$, $\chi_1=\chi_2=0.109$, $M_{\rm f}=70\,M_\odot$, and $\chi_{\rm f}=0.7$, at an optimal post-peak network SNR of 40.
    All models are analyzed from the amplitude peak.
    The left, middle, and right panels compare SBW models using the first one, two, and three basis waveforms with QNM models including the fundamental mode ($220$), the fundamental mode and first overtone ($220+221$), and the fundamental mode and first two overtones ($220+221+222$), respectively.
    Solid and dashed curves represent the SBW and QNM models, respectively, with thin and thick curves indicating the 50\% and 90\% credible regions.
    The black stars indicate the injected parameters.
    }
    \label{fig:inj_recovery_chif_07_q1p5}
\end{figure*}

Figure~\ref{fig:inj_recovery_chif_07_q1p5} compares the posterior distributions of the remnant mass and spin obtained with the SBW and QNM models for a representative injection with $\chi_{\rm f}=0.7$ and $q=1.5$.
The SBW models recover the injected parameters more accurately than the QNM models, even when only a few basis waveforms are included.
In contrast, the QNM models yield posterior distributions displaced from the injected parameters when applied directly from the peak.
Since both models have the same number of free parameters for each $K$, this difference highlights the importance of the choice of basis functions rather than the number of components.

The results also illustrate a trade-off between waveform flexibility and estimation precision, as including higher-order SBWs generally leads to weaker constraints on the remnant parameters.
For a fixed number of components, the SBW and QNM models yield comparable credible interval widths for $M_{\rm f}$, particularly when two or three components are included, whereas the SBW models tend to give wider intervals for $\chi_{\rm f}$.
However, the narrower posteriors obtained with the QNM models do not necessarily imply more accurate estimates, since they are systematically displaced from the injected parameters when the analysis starts at the peak.
By contrast, the results using the SBW models remain consistent with the injected values within the 90\% credible regions.
Importantly, the SBW models allow the analysis to begin at the peak without requiring a choice of the starting time at which a truncated QNM expansion becomes valid.

\begin{figure*}
    \centering
    \includegraphics[width=0.9\linewidth]{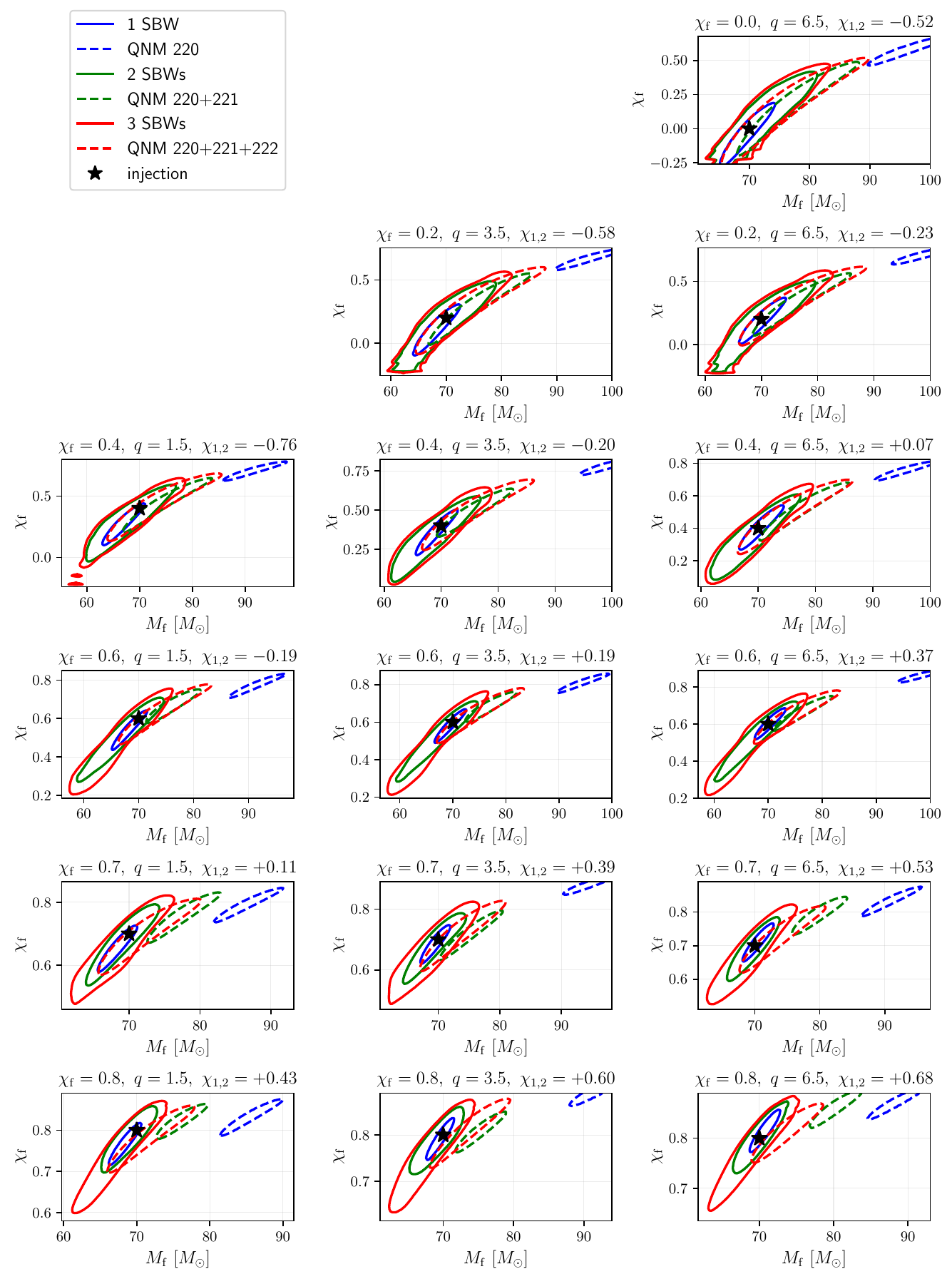}
    \caption{
    Joint marginalized posterior distributions of the remnant mass $M_{\rm f}$ and spin $\chi_{\rm f}$ for different progenitor configurations shown in Table~\ref{tb:injection_configs}.
    All injections have $M_{\rm f}=70\,M_\odot$ and an optimal post-peak network SNR of 40. 
    The analyses start at the amplitude peak.
    }
    \label{fig:inj_recovery_various_config}
\end{figure*}

We next examine the dependence of the parameter-estimation results on the progenitor mass ratio and remnant spin.
Figure~\ref{fig:inj_recovery_various_config} shows the posteriors for the injection configurations listed in Table~\ref{tb:injection_configs}.
The posteriors generally broaden as more SBWs are included, reflecting the increased flexibility of the waveform model.
A strong correlation between $M_{\rm f}$ and $\chi_{\rm f}$ is also observed as in Fig.~\ref{fig:inj_recovery_chif_07_q1p5}, particularly for small remnant spins.
The results using the SBW models remain consistent with the injected remnant parameters within the 90\% credible regions for all configurations considered, whereas the QNM models lead to systematic offsets from the injected values.

These findings demonstrate the potential of the SBW models for accurately estimating the remnant BH mass and spin using only the post-peak signal.
In the next section, we discuss possible extensions toward applications to observational data.

\section{Discussion}
\label{sec:discussion}

Several directions remain for future investigation:
\begin{itemize}
    
    \item \textit{Extension to more general BBH mergers.}
    Investigating the universality of post-peak waveforms requires accurate waveforms densely covering a broad range of binary parameters.
    For this reason, we employ \texttt{NRHybSur3dq8\_CCE}, a surrogate model constructed from high-accuracy NR waveforms from non-precessing BBH mergers extracted using the CCE method~\cite{Yoo:2023spi}.
    Although surrogate models for precessing BBH mergers, such as \texttt{NRSur7dq4}~\cite{Varma:2019csw}, are available, they are not trained on CCE waveforms.
    While CCE waveforms for precessing BBH mergers are already available~\cite{mitman_2022}, a corresponding surrogate model covering a broad precessing parameter space is not yet available.
    Once such a model becomes available, extending the present analysis to precessing BBH mergers will be an important step toward assessing the generality of the low-dimensional structure of post-peak waveforms.
    
    Another important direction is to investigate whether this universality persists in the large-mass-ratio regime.
    In this regime, BH perturbation theory allows post-peak waveforms to be computed for a variety of particle plunge trajectories.
    By examining the excitation of QNMs from first principles and its dependence on the plunge trajectory, it would be possible to gain insight into the physical origin of the observed universality.
    A detailed investigation along these lines is in preparation~\cite{Yin:inprep}.

    \item \textit{Testing deviations from general relativity.}
    Our results show that post-peak waveforms from nonprecessing BBH mergers in GR can be accurately represented by a small number of SBWs across a broad range of progenitor parameters.
    This raises the question of whether deviations from the low-dimensional waveform space spanned by the GR-based SBWs can serve as a sensitive probe of modified gravity.
    
    Conventional parametrized tests of GR can suffer from strong correlations between beyond-GR parameters and source parameters, as well as degeneracies among different deviation parameters, limiting their ability to constrain departures from GR.
    Such degeneracies arise not only in parametrized ringdown tests (e.g.,~\cite{Ghosh:2021mrv, Carullo:2021dui, LIGOScientific:2026wpt}) but also in tests involving the inspiral and merger phases (e.g.,~\cite{Pai:2012mv, Datta:2022izc, Saleem:2021nsb, Mehta:2022pcn, Payne:2023kwj, Watarai:2023yky, Pompili:2025cdc, Mahapatra:2025cwk, Watarai:2025hsb, Seymour:2026bjg}).
    A complementary approach would be to test whether an observed post-peak waveform can be reproduced by the GR-based SBWs without explicitly introducing additional beyond-GR parameters.
    However, it remains important to investigate whether potential deviations can be distinguished from variations in the remnant mass, spin, and SBW amplitudes, as well as waveform-modeling uncertainties.

    \item \textit{Application to LVK observations.}
    Applying the SBW-based templates to real GW events observed by the LVK network requires extending the waveform models to include higher-order multipoles for accurate parameter estimation.
    In particular, a consistent treatment of the different amplitude-peak times of individual modes is necessary to construct a practical multimode template for GW data analysis.
    Such an extension would enable independent and accurate estimates of the remnant mass and spin from post-peak signals, contributing to generic tests of GR, such as inspiral--merger--ringdown consistency tests or tests of the BH area law.
    
    The SBW approach may be particularly advantageous for high-mass BBH mergers, such as GW190521~\cite{LIGOScientific:2020iuh} and GW231123~\cite{LIGOScientific:2025rsn}, where only a limited number of inspiral cycles are observable and the merger--ringdown phase dominates the detected signal.
    By incorporating the signal immediately after the amplitude peak, SBW-based templates could make more effective use of the available post-peak information than conventional truncated QNM models.
\end{itemize}

\section{Conclusion}
\label{sec:conclusion}
In this work, we discovered and investigated a nearly universal temporal structure in post-peak waveforms from nonprecessing BBH mergers using singular value decomposition of accurate NR surrogate waveforms.
By considering different progenitor configurations with identical remnant spins, we found a pronounced hierarchy in the singular values, revealing that post-peak waveforms can be accurately approximated within a remarkably low-dimensional linear subspace.
Importantly, this property is not a trivial consequence of the two-dimensional progenitor parameter space remaining after fixing the remnant spin, because a two-parameter family of waveforms does not necessarily lie close to a low-dimensional linear subspace.
The singular-value hierarchy is particularly pronounced for the dominant $(\ell,m)=(2,2)$ mode, although similar behavior is observed for higher multipoles.
We further demonstrated that a small number of SBWs can accurately reconstruct individual post-peak waveforms across a broad range of progenitor configurations.

We also investigated the structure of the leading SBWs and their dependence on the progenitor parameters.
The first SBW captures a nearly universal temporal structure characterized by the remnant spin, while the second and third SBWs predominantly encode mass-ratio- and progenitor spin-dependent variations, respectively, for the $(2,2)$ mode.
Remarkably, this distinction emerges without explicitly incorporating information about the progenitor parameters into the SVD.
Our QNM-filtering analysis further indicates that the SBWs do not correspond one-to-one to individual QNM overtones, but instead capture different combinations of contributions to the full post-peak waveform.

Finally, we demonstrated the potential of SBWs for independent remnant parameter estimation through zero-noise injection-recovery tests using the LIGO Hanford and Livingston detectors.
By comparing SBW and QNM models with the same number of complex amplitudes, we showed that the SBW models can recover the remnant mass and spin more accurately when the analysis starts at the amplitude peak.
Unlike truncated QNM models,
whose applicable starting time is ambiguous, the SBW models provide a well-defined starting time at the amplitude peak by construction.
Our findings reveal a nearly universal structure in the full post-peak waveform and demonstrate its potential as a new tool for GW data analysis complementary to conventional QNM-based modeling.

\acknowledgements
We thank Sizheng Ma, Naritaka Oshita, Brian Seymour, Colin Weller, and Yucheng Yin for helpful discussions.
D.W. is supported by the Japan Society for the Promotion of Science (JSPS), KAKENHI Grant No. 23KJ06945 and the JSPS Overseas Research Fellowships program.
A.L. acknowledges support from the Fannie and John Hertz Foundation through a Hertz Fellowship. A.L. and Y.C. are supported by the Brinson Foundation, the Simons Foundation (Award Number 568762), and by US NSF Grants PHY--2309211 and PHY--2309231.

%\newpage
\bibliographystyle{apsrev4-2}
\bibliography{reference}

@article{MaganaZertuche:2024ajz,
    author = "Maga{\~n}a Zertuche, Lorena and others",
    title = "{High-precision ringdown surrogate model for nonprecessing binary black holes}",
    eprint = "2408.05300",
    archivePrefix = "arXiv",
    primaryClass = "gr-qc",
    doi = "10.1103/q7sy-g3kl",
    journal = "Phys. Rev. D",
    volume = "112",
    number = "2",
    pages = "024077",
    year = "2025"
}

@article{Giesler:2024hcr,
    author = "Giesler, Matthew and others",
    title = "{Overtones and nonlinearities in binary black hole ringdowns}",
    eprint = "2411.11269",
    archivePrefix = "arXiv",
    primaryClass = "gr-qc",
    reportNumber = "YITP-24-154, RIKEN-iTHEMS-Report-24",
    doi = "10.1103/PhysRevD.111.084041",
    journal = "Phys. Rev. D",
    volume = "111",
    number = "8",
    pages = "084041",
    year = "2025"
}

@article{Yoo:2023spi,
    author = "Yoo, Jooheon and others",
    title = "{Numerical relativity surrogate model with memory effects and post-Newtonian hybridization}",
    eprint = "2306.03148",
    archivePrefix = "arXiv",
    primaryClass = "gr-qc",
    doi = "10.1103/PhysRevD.108.064027",
    journal = "Phys. Rev. D",
    volume = "108",
    number = "6",
    pages = "064027",
    year = "2023"
}

@article{Varma:2018mmi,
    author = "Varma, Vijay and Field, Scott E. and Scheel, Mark A. and Blackman, Jonathan and Kidder, Lawrence E. and Pfeiffer, Harald P.",
    title = "{Surrogate model of hybridized numerical relativity binary black hole waveforms}",
    eprint = "1812.07865",
    archivePrefix = "arXiv",
    primaryClass = "gr-qc",
    doi = "10.1103/PhysRevD.99.064045",
    journal = "Phys. Rev. D",
    volume = "99",
    number = "6",
    pages = "064045",
    year = "2019"
}

@article{LIGOScientific:2025rid,
    author = "Abac, A. G. and others",
    collaboration = "LIGO Scientific, Virgo, KAGRA",
    title = "{GW250114: Testing Hawking{\textquoteright}s Area Law and the Kerr Nature of Black Holes}",
    eprint = "2509.08054",
    archivePrefix = "arXiv",
    primaryClass = "gr-qc",
    reportNumber = "LIGO-P2500421",
    doi = "10.1103/kw5g-d732",
    journal = "Phys. Rev. Lett.",
    volume = "135",
    number = "11",
    pages = "111403",
    year = "2025"
}

@article{Stein:2019mop,
    author = "Stein, Leo C.",
    title = "{qnm: A Python package for calculating Kerr quasinormal modes, separation constants, and spherical-spheroidal mixing coefficients}",
    eprint = "1908.10377",
    archivePrefix = "arXiv",
    primaryClass = "gr-qc",
    doi = "10.21105/joss.01683",
    journal = "J. Open Source Softw.",
    volume = "4",
    number = "42",
    pages = "1683",
    year = "2019"
}

@misc{mitman_2022,
    title     = {{SXS BBH CCE Catalog}},
    author    = {Mitman, Keefe},
    year      = {2022},
    month     = jul,
    publisher = {CaltechDATA},
    doi       = {10.22002/D1.20236},
    url       = {https://doi.org/10.22002/D1.20236}
}

@unpublished{Yin:inprep,
    author = {Yin, Yucheng and Lo, Rico K. L. and Watarai, Daiki and Chen, Yanbei},
    note   = {In preparation}
}

@misc{LIGOScientific:2026wfs,
    author = "Abac, A. G. and others",
    collaboration = "LIGO Scientific, VIRGO, KAGRA",
    title = "{GWTC-5.0: Observations from the Second Part of the Fourth LIGO-Virgo-KAGRA Observing Run and Updates to the Gravitational-Wave Transient Catalog}",
    eprint = "2605.27225",
    archivePrefix = "arXiv",
    primaryClass = "gr-qc",
    reportNumber = "LIGO-P2600152",
    month = "5",
    year = "2026"
}

@article{LIGOScientific:2025slb,
    author = "Abac, A. G. and others",
    collaboration = "LIGO Scientific, VIRGO, KAGRA",
    title = "{GWTC-4.0: Updating the Gravitational-Wave Transient Catalog with Observations from the First Part of the Fourth LIGO-Virgo-KAGRA Observing Run}",
    eprint = "2508.18082",
    archivePrefix = "arXiv",
    primaryClass = "gr-qc",
    reportNumber = "LIGO-P2400386",
    doi = "10.3847/2041-8213/ae2c74",
    journal = "Astrophys. J. Lett.",
    volume = "1004",
    number = "2",
    pages = "L22",
    year = "2026"
}

@article{KAGRA:2021vkt,
    author = "Abbott, R. and others",
    collaboration = "KAGRA, VIRGO, LIGO Scientific",
    title = "{GWTC-3: Compact Binary Coalescences Observed by LIGO and Virgo during the Second Part of the Third Observing Run}",
    eprint = "2111.03606",
    archivePrefix = "arXiv",
    primaryClass = "gr-qc",
    reportNumber = "LIGO-P2000318",
    doi = "10.1103/PhysRevX.13.041039",
    journal = "Phys. Rev. X",
    volume = "13",
    number = "4",
    pages = "041039",
    year = "2023"
}

@article{LIGOScientific:2020ibl,
    author = "Abbott, R. and others",
    collaboration = "LIGO Scientific, Virgo",
    title = "{GWTC-2: Compact Binary Coalescences Observed by LIGO and Virgo During the First Half of the Third Observing Run}",
    eprint = "2010.14527",
    archivePrefix = "arXiv",
    primaryClass = "gr-qc",
    reportNumber = "P2000061",
    doi = "10.1103/PhysRevX.11.021053",
    journal = "Phys. Rev. X",
    volume = "11",
    pages = "021053",
    year = "2021"
}

@article{LIGOScientific:2018mvr,
    author = "Abbott, B. P. and others",
    collaboration = "LIGO Scientific, Virgo",
    title = "{GWTC-1: A Gravitational-Wave Transient Catalog of Compact Binary Mergers Observed by LIGO and Virgo during the First and Second Observing Runs}",
    eprint = "1811.12907",
    archivePrefix = "arXiv",
    primaryClass = "astro-ph.HE",
    reportNumber = "LIGO-P1800307",
    doi = "10.1103/PhysRevX.9.031040",
    journal = "Phys. Rev. X",
    volume = "9",
    number = "3",
    pages = "031040",
    year = "2019"
}

@article{LIGOScientific:2016lio,
    author = "Abbott, B. P. and others",
    collaboration = "LIGO Scientific, Virgo",
    title = "{Tests of general relativity with GW150914}",
    eprint = "1602.03841",
    archivePrefix = "arXiv",
    primaryClass = "gr-qc",
    reportNumber = "LIGO-P1500213",
    doi = "10.1103/PhysRevLett.116.221101",
    journal = "Phys. Rev. Lett.",
    volume = "116",
    number = "22",
    pages = "221101",
    year = "2016",
    note = "[Erratum: Phys.Rev.Lett. 121, 129902 (2018)]"
}

@article{LIGOScientific:2020tif,
    author = "Abbott, R. and others",
    collaboration = "LIGO Scientific, Virgo",
    title = "{Tests of general relativity with binary black holes from the second LIGO-Virgo gravitational-wave transient catalog}",
    eprint = "2010.14529",
    archivePrefix = "arXiv",
    primaryClass = "gr-qc",
    reportNumber = "LIGO-P2000091",
    doi = "10.1103/PhysRevD.103.122002",
    journal = "Phys. Rev. D",
    volume = "103",
    number = "12",
    pages = "122002",
    year = "2021"
}

@article{LIGOScientific:2021sio,
    author = "Abbott, R. and others",
    collaboration = "LIGO Scientific, VIRGO, KAGRA",
    title = "{Tests of General Relativity with GWTC-3}",
    eprint = "2112.06861",
    archivePrefix = "arXiv",
    primaryClass = "gr-qc",
    reportNumber = "LIGO-P2100275",
    doi = "10.1103/PhysRevD.112.084080",
    journal = "Phys. Rev. D",
    volume = "112",
    number = "8",
    pages = "084080",
    year = "2025"
}

@misc{LIGOScientific:2026wpt,
    author = "Abac, A. G. and others",
    collaboration = "LIGO Scientific, VIRGO, KAGRA",
    title = "{GWTC-4.0: Tests of General Relativity. III. Tests of the Remnants}",
    eprint = "2603.19021",
    archivePrefix = "arXiv",
    primaryClass = "gr-qc",
    reportNumber = "LIGO-P2500067",
    month = "3",
    year = "2026"
}

@misc{LIGOScientific:2026oim,
    author = "Abac, A. G. and others",
    collaboration = "LIGO Scientific, VIRGO, KAGRA",
    title = "{GWTC-5.0: Tests of General Relativity}",
    eprint = "2607.19293",
    archivePrefix = "arXiv",
    primaryClass = "gr-qc",
    reportNumber = "LIGO-P2500781",
    month = "7",
    year = "2026"
}

@article{Giesler:2019uxc,
    author = "Giesler, Matthew and Isi, Maximiliano and Scheel, Mark A. and Teukolsky, Saul",
    title = "{Black Hole Ringdown: The Importance of Overtones}",
    eprint = "1903.08284",
    archivePrefix = "arXiv",
    primaryClass = "gr-qc",
    doi = "10.1103/PhysRevX.9.041060",
    journal = "Phys. Rev. X",
    volume = "9",
    number = "4",
    pages = "041060",
    year = "2019"
}

@article{Oshita:2021iyn,
    author = "Oshita, Naritaka",
    title = "{Ease of excitation of black hole ringing: Quantifying the importance of overtones by the excitation factors}",
    eprint = "2109.09757",
    archivePrefix = "arXiv",
    primaryClass = "gr-qc",
    reportNumber = "RIKEN-iTHEMS-Report-21",
    doi = "10.1103/PhysRevD.104.124032",
    journal = "Phys. Rev. D",
    volume = "104",
    number = "12",
    pages = "124032",
    year = "2021"
}

@article{Cheung:2022rbm,
    author = "Cheung, Mark Ho-Yeuk and others",
    title = "{Nonlinear Effects in Black Hole Ringdown}",
    eprint = "2208.07374",
    archivePrefix = "arXiv",
    primaryClass = "gr-qc",
    doi = "10.1103/PhysRevLett.130.081401",
    journal = "Phys. Rev. Lett.",
    volume = "130",
    number = "8",
    pages = "081401",
    year = "2023"
}

@article{Mitman:2022qdl,
    author = "Mitman, Keefe and others",
    title = "{Nonlinearities in Black Hole Ringdowns}",
    eprint = "2208.07380",
    archivePrefix = "arXiv",
    primaryClass = "gr-qc",
    doi = "10.1103/PhysRevLett.130.081402",
    journal = "Phys. Rev. Lett.",
    volume = "130",
    number = "8",
    pages = "081402",
    year = "2023"
}

@article{DeAmicis:2024eoy,
    author = "De Amicis, Marina and others",
    title = "{Late-Time Tails in Nonlinear Evolutions of Merging Black Holes}",
    eprint = "2412.06887",
    archivePrefix = "arXiv",
    primaryClass = "gr-qc",
    doi = "10.1103/2brx-xnyr",
    journal = "Phys. Rev. Lett.",
    volume = "135",
    number = "17",
    pages = "171401",
    year = "2025"
}

@article{Ma:2024hzq,
    author = "Ma, Sizheng and Scheel, Mark A. and Moxon, Jordan and Nelli, Kyle C. and Deppe, Nils and Kidder, Lawrence E. and Throwe, William and Vu, Nils L.",
    title = "{Merging black holes with Cauchy-characteristic matching: Computation of late-time tails}",
    eprint = "2412.06906",
    archivePrefix = "arXiv",
    primaryClass = "gr-qc",
    doi = "10.1103/jd26-8q5w",
    journal = "Phys. Rev. D",
    volume = "112",
    number = "2",
    pages = "024003",
    year = "2025"
}

@article{DeAmicis:2025xuh,
    author = "De Amicis, Marina and Cannizzaro, Enrico and Carullo, Gregorio and Sberna, Laura",
    title = "{Dynamical quasinormal mode excitation}",
    eprint = "2506.21668",
    archivePrefix = "arXiv",
    primaryClass = "gr-qc",
    doi = "10.1103/bgjv-lvyd",
    journal = "Phys. Rev. D",
    volume = "113",
    number = "2",
    pages = "024048",
    year = "2026"
}

@misc{Oshita:2025qmn,
    author = "Oshita, Naritaka and Ma, Sizheng and Chen, Yanbei and Yang, Huan",
    title = "{Probing Direct Waves in Black Hole Ringdowns}",
    eprint = "2509.09165",
    archivePrefix = "arXiv",
    primaryClass = "gr-qc",
    reportNumber = "YITP-25-141, RIKEN-iTHEMS-Report-25",
    month = "9",
    year = "2025"
}

@misc{Kuntz:2026xep,
    author = "Kuntz, Adrien and Della Rocca, Matteo",
    title = "{Vanishing of all redshift modes in Schwarzschild ringdown}",
    eprint = "2606.07173",
    archivePrefix = "arXiv",
    primaryClass = "gr-qc",
    month = "6",
    year = "2026"
}

@misc{Han:2026cgd,
    author = "Han, Wen-Biao and Jiang, Ye",
    title = "{Horizon-redshift transfer in black-hole direct-wave damping}",
    eprint = "2607.08570",
    archivePrefix = "arXiv",
    primaryClass = "gr-qc",
    month = "7",
    year = "2026"
}

@misc{Ma:2026hcb,
    author = "Ma, Sizheng and Wang, Hai-Yang",
    title = "{Foundations of Direct Waves in Schwarzschild Ringdown}",
    eprint = "2607.06677",
    archivePrefix = "arXiv",
    primaryClass = "gr-qc",
    month = "7",
    year = "2026"
}

@misc{Cheung:2026gfd,
    author = "Cheung, Mark Ho-Yeuk",
    title = "{How much of the black hole ringdown is sourced within the light ring?}",
    eprint = "2608.29466",
    archivePrefix = "arXiv",
    primaryClass = "gr-qc",
    month = "8",
    year = "2026"
}

@misc{Sun:2026mto,
    author = "Sun, Ling and Ma, Sizheng and Chen, Patrick P. and Laeuger, Andrew and Lu, Neil and Chen, Yanbei",
    title = "{Complex frequency evolution of direct waves from binary black hole mergers}",
    eprint = "2608.23209",
    archivePrefix = "arXiv",
    primaryClass = "gr-qc",
    month = "8",
    year = "2026"
}

@misc{Kubota:2026qjh,
    author = "Kubota, Kei-ichiro and Manita, Yusuke and Motohashi, Hayato and Watarai, Daiki",
    title = "{Exact Cancellation of Horizon Modes in Kerr Ringdown}",
    eprint = "2609.07326",
    archivePrefix = "arXiv",
    primaryClass = "gr-qc",
    reportNumber = "RESCEU-23/26",
    month = "9",
    year = "2026"
}

@misc{Weller:2026wjh,
    author = "Weller, Colin and Laeuger, Andrew and Li, Fulin and Lu, Neil and Nathan, Rowina S. and Ma, Sizheng and Chen, Yanbei and Sun, Ling",
    title = "{From driven oscillations to free ringdown: a particle plunging into Kerr}",
    eprint = "2609.09531",
    archivePrefix = "arXiv",
    primaryClass = "gr-qc",
    month = "9",
    year = "2026"
}

@misc{Nakamoto:2026rah,
    author = "Nakamoto, Nao and Oshita, Naritaka and Takeda, Hiroki",
    title = "{Theoretical Aspects of Direct Waves in Kerr Black Holes: Pole-Splitting Method for Ringdown Analysis}",
    eprint = "2609.11908",
    archivePrefix = "arXiv",
    primaryClass = "gr-qc",
    reportNumber = "RIKEN-iTHEMS-Report-26",
    month = "9",
    year = "2026"
}

@misc{Dyer:2026sox,
    author = "Dyer, Richard and Kankani, Anuj and Marks, Gareth Arturo and McWilliams, Sean T. and Moore, Christopher J.",
    title = "{Moving Beyond Quasinormal Modes and Reinterpreting Direct Waves in Binary Black Hole Merger-Ringdowns}",
    eprint = "2610.25176",
    archivePrefix = "arXiv",
    primaryClass = "gr-qc",
    month = "10",
    year = "2026"
}

@misc{Laeuger:2026nqk,
    author = "Laeuger, Andrew and Weller, Colin and Sun, Ling and Koro, Aleyna and Chen, Patrick P. and Ma, Sizheng and Chen, Yanbei",
    title = "{Tracing source imprints on the gravitational direct wave}",
    eprint = "2611.03632",
    archivePrefix = "arXiv",
    primaryClass = "gr-qc",
    month = "11",
    year = "2026"
}

@misc{Kuntz:2026crc,
    author = "Kuntz, Adrien",
    title = "{The Start Time of Ringdown}",
    eprint = "2611.05472",
    archivePrefix = "arXiv",
    primaryClass = "gr-qc",
    month = "11",
    year = "2026"
}

@misc{Ma:2026qbq,
    author = "Ma, Sizheng",
    title = "{Prompt Response from Plunging Sources in Schwarzschild Spacetime}",
    eprint = "2604.08680",
    archivePrefix = "arXiv",
    primaryClass = "gr-qc",
    month = "4",
    year = "2026"
}

@article{Kankani:2026byb,
    author = "Kankani, Anuj and McWilliams, Sean T.",
    title = "{Direct waves in black hole binary mergers: Insights from the backward one-body model}",
    eprint = "2603.15474",
    archivePrefix = "arXiv",
    primaryClass = "gr-qc",
    doi = "10.1103/kjjd-nk8f",
    journal = "Phys. Rev. D",
    volume = "114",
    number = "8",
    pages = "084025",
    year = "2026"
}

@article{Berti:2025hly,
    author = "Berti, Emanuele and others",
    editor = "Berti, Emanuele and Cardoso, Vitor and Carullo, Gregorio",
    title = "{Black hole spectroscopy: from theory to experiment}",
    eprint = "2505.23895",
    archivePrefix = "arXiv",
    primaryClass = "gr-qc",
    reportNumber = "RUP-25-10; YITP-25-64; RIKEN-iTHEMS-Report-25",
    doi = "10.1088/1361-6382/ae59e2",
    journal = "Class. Quant. Grav.",
    volume = "43",
    number = "12",
    pages = "123001",
    year = "2026"
}

@article{Dreyer:2003bv,
    author = "Dreyer, Olaf and Kelly, Bernard J. and Krishnan, Badri and Finn, Lee Samuel and Garrison, David and Lopez-Aleman, Ramon",
    title = "{Black hole spectroscopy: Testing general relativity through gravitational wave observations}",
    eprint = "gr-qc/0309007",
    archivePrefix = "arXiv",
    doi = "10.1088/0264-9381/21/4/003",
    journal = "Class. Quant. Grav.",
    volume = "21",
    pages = "787--804",
    year = "2004"
}

@article{Gossan:2011ha,
    author = "Gossan, S. and Veitch, J. and Sathyaprakash, B. S.",
    title = "{Bayesian model selection for testing the no-hair theorem with black hole ringdowns}",
    eprint = "1111.5819",
    archivePrefix = "arXiv",
    primaryClass = "gr-qc",
    doi = "10.1103/PhysRevD.85.124056",
    journal = "Phys. Rev. D",
    volume = "85",
    pages = "124056",
    year = "2012"
}

@article{LIGOScientific:2025wao,
    author = "Abac, A. G. and others",
    collaboration = "LIGO Scientific, Virgo, KAGRA",
    title = "{Black Hole Spectroscopy and Tests of General Relativity with GW250114}",
    eprint = "2509.08099",
    archivePrefix = "arXiv",
    primaryClass = "gr-qc",
    reportNumber = "LIGO P2500461",
    doi = "10.1103/6c61-fm1n",
    journal = "Phys. Rev. Lett.",
    volume = "136",
    number = "4",
    pages = "041403",
    year = "2026"
}

@article{Isi:2020tac,
    author = "Isi, Maximiliano and Farr, Will M. and Giesler, Matthew and Scheel, Mark A. and Teukolsky, Saul A.",
    title = "{Testing the Black-Hole Area Law with GW150914}",
    eprint = "2012.04486",
    archivePrefix = "arXiv",
    primaryClass = "gr-qc",
    reportNumber = "LIGO-P2000507",
    doi = "10.1103/PhysRevLett.127.011103",
    journal = "Phys. Rev. Lett.",
    volume = "127",
    number = "1",
    pages = "011103",
    year = "2021"
}

@article{Correia:2023ipz,
    author = "Correia, Alex and Capano, Collin D.",
    title = "{Sky marginalization in black hole spectroscopy and tests of the area theorem}",
    eprint = "2312.15146",
    archivePrefix = "arXiv",
    primaryClass = "gr-qc",
    doi = "10.1103/PhysRevD.110.044018",
    journal = "Phys. Rev. D",
    volume = "110",
    number = "4",
    pages = "044018",
    year = "2024"
}

@misc{Vangstein:2026osl,
    author = "Vangstein, Selma and Moore, Christopher J.",
    title = "{On the Interpretation of Tests of the Horizon Area Law}",
    eprint = "2610.36162",
    archivePrefix = "arXiv",
    primaryClass = "gr-qc",
    month = "10",
    year = "2026"
}

@article{Cabero:2017avf,
    author = "Cabero, Miriam and Capano, Collin D. and Fischer-Birnholtz, Ofek and Krishnan, Badri and Nielsen, Alex B. and Nitz, Alexander H. and Biwer, Christopher M.",
    title = "{Observational tests of the black hole area increase law}",
    eprint = "1711.09073",
    archivePrefix = "arXiv",
    primaryClass = "gr-qc",
    doi = "10.1103/PhysRevD.97.124069",
    journal = "Phys. Rev. D",
    volume = "97",
    number = "12",
    pages = "124069",
    year = "2018"
}

@article{Ghosh:2016qgn,
    author = "Ghosh, Abhirup and others",
    title = "{Testing general relativity using golden black-hole binaries}",
    eprint = "1602.02453",
    archivePrefix = "arXiv",
    primaryClass = "gr-qc",
    reportNumber = "LIGO-P1500185-V10, ICTS-2016-1, LIGO-P1500185-V11",
    doi = "10.1103/PhysRevD.94.021101",
    journal = "Phys. Rev. D",
    volume = "94",
    number = "2",
    pages = "021101",
    year = "2016"
}

@article{Ghosh:2017gfp,
    author = "Ghosh, Abhirup and Johnson-Mcdaniel, Nathan K. and Ghosh, Archisman and Mishra, Chandra Kant and Ajith, Parameswaran and Del Pozzo, Walter and Berry, Christopher P. L. and Nielsen, Alex B. and London, Lionel",
    title = "{Testing general relativity using gravitational wave signals from the inspiral, merger and ringdown of binary black holes}",
    eprint = "1704.06784",
    archivePrefix = "arXiv",
    primaryClass = "gr-qc",
    reportNumber = "LIGO-P1700006, ICTS-2017-3",
    doi = "10.1088/1361-6382/aa972e",
    journal = "Class. Quant. Grav.",
    volume = "35",
    number = "1",
    pages = "014002",
    year = "2018"
}

@article{LIGOScientific:2020iuh,
    author = "Abbott, R. and others",
    collaboration = "LIGO Scientific, Virgo",
    title = "{GW190521: A Binary Black Hole Merger with a Total Mass of $150  M_{\odot}$}",
    eprint = "2009.01075",
    archivePrefix = "arXiv",
    primaryClass = "gr-qc",
    doi = "10.1103/PhysRevLett.125.101102",
    journal = "Phys. Rev. Lett.",
    volume = "125",
    number = "10",
    pages = "101102",
    year = "2020"
}

@article{LIGOScientific:2025rsn,
    author = "Abac, A. G. and others",
    collaboration = "LIGO Scientific, VIRGO, KAGRA",
    title = "{GW231123: A Binary Black Hole Merger with Total Mass 190{\textendash}265 M$_{⊙}$}",
    eprint = "2507.08219",
    archivePrefix = "arXiv",
    primaryClass = "astro-ph.HE",
    reportNumber = "DCC: P2500026-v6, DCC: P2500026-v8",
    doi = "10.3847/2041-8213/ae0c9c",
    journal = "Astrophys. J. Lett.",
    volume = "993",
    number = "1",
    pages = "L25",
    year = "2025"
}

@article{Payne:2023kwj,
    author = "Payne, Ethan and Isi, Maximiliano and Chatziioannou, Katerina and Farr, Will M.",
    title = "{Fortifying gravitational-wave tests of general relativity against astrophysical assumptions}",
    eprint = "2309.04528",
    archivePrefix = "arXiv",
    primaryClass = "gr-qc",
    doi = "10.1103/PhysRevD.108.124060",
    journal = "Phys. Rev. D",
    volume = "108",
    number = "12",
    pages = "124060",
    year = "2023"
}

@article{Mehta:2022pcn,
    author = "Mehta, Ajit Kumar and Buonanno, Alessandra and Cotesta, Roberto and Ghosh, Abhirup and Sennett, Noah and Steinhoff, Jan",
    title = "{Tests of general relativity with gravitational-wave observations using a flexible theory-independent method}",
    eprint = "2203.13937",
    archivePrefix = "arXiv",
    primaryClass = "gr-qc",
    reportNumber = "LIGO-P2200083-v2",
    doi = "10.1103/PhysRevD.107.044020",
    journal = "Phys. Rev. D",
    volume = "107",
    number = "4",
    pages = "044020",
    year = "2023"
}

@article{Seymour:2026bjg,
    author = "Seymour, Brian C. and Golomb, Jacob and Chen, Yanbei",
    title = "{Inspiral tests of general relativity and waveform geometry}",
    eprint = "2602.17524",
    archivePrefix = "arXiv",
    primaryClass = "gr-qc",
    doi = "10.1103/nw3l-qld4",
    journal = "Phys. Rev. D",
    volume = "114",
    number = "2",
    pages = "024059",
    year = "2026"
}

@article{Ghosh:2021mrv,
    author = "Ghosh, Abhirup and Brito, Richard and Buonanno, Alessandra",
    title = "{Constraints on quasinormal-mode frequencies with LIGO-Virgo binary{\textendash}black-hole observations}",
    eprint = "2104.01906",
    archivePrefix = "arXiv",
    primaryClass = "gr-qc",
    reportNumber = "LIGO-P2100106",
    doi = "10.1103/PhysRevD.103.124041",
    journal = "Phys. Rev. D",
    volume = "103",
    number = "12",
    pages = "124041",
    year = "2021"
}

@article{Watarai:2023yky,
    author = "Watarai, Daiki and Nishizawa, Atsushi and Cannon, Kipp",
    title = "{Physically consistent gravitational waveform for capturing beyond general relativity effects in the compact object merger phase}",
    eprint = "2309.14061",
    archivePrefix = "arXiv",
    primaryClass = "gr-qc",
    reportNumber = "RESCEU-21/23",
    doi = "10.1103/PhysRevD.109.084058",
    journal = "Phys. Rev. D",
    volume = "109",
    number = "8",
    pages = "084058",
    year = "2024"
}

@article{Watarai:2025hsb,
    author = "Watarai, Daiki and Nishizawa, Atsushi and Takeda, Hiroki and Imafuku, Hayato and Cannon, Kipp",
    title = "{Observational constraints on the nonlinear regime of gravity with a parametrized beyond-GR gravitational waveform model}",
    eprint = "2509.17592",
    archivePrefix = "arXiv",
    primaryClass = "gr-qc",
    reportNumber = "RESCEU-20/25",
    doi = "10.1103/tskz-hmrp",
    journal = "Phys. Rev. D",
    volume = "113",
    number = "2",
    pages = "024015",
    year = "2026"
}

@article{Pai:2012mv,
    author = "Pai, Archana and Arun, K. G.",
    title = "{Singular value decomposition in parametrised tests of post-Newtonian theory}",
    eprint = "1207.1943",
    archivePrefix = "arXiv",
    primaryClass = "gr-qc",
    reportNumber = "LIGO-DOCUMENT-P1200075",
    doi = "10.1088/0264-9381/30/2/025011",
    journal = "Class. Quant. Grav.",
    volume = "30",
    pages = "025011",
    year = "2013"
}

@article{Datta:2022izc,
    author = "Datta, Sayantani and Saleem, M. and Arun, K. G. and Sathyaprakash, B. S.",
    title = "{Multiparameter tests of general relativity using a principle component analysis with next-generation gravitational-wave detectors}",
    eprint = "2208.07757",
    archivePrefix = "arXiv",
    primaryClass = "gr-qc",
    doi = "10.1103/PhysRevD.109.044036",
    journal = "Phys. Rev. D",
    volume = "109",
    number = "4",
    pages = "044036",
    year = "2024"
}

@article{Mahapatra:2025cwk,
    author = "Mahapatra, Parthapratim and others",
    title = "{Confronting general relativity with principal component analysis: Simulations and results from GWTC-3 events}",
    eprint = "2508.06862",
    archivePrefix = "arXiv",
    primaryClass = "gr-qc",
    reportNumber = "LIGO preprint number P2500459",
    doi = "10.1103/c1sj-jc4v",
    journal = "Phys. Rev. D",
    volume = "112",
    number = "10",
    pages = "104007",
    year = "2025"
}

@article{Saleem:2021nsb,
    author = "Saleem, Muhammed and Datta, Sayantani and Arun, K. G. and Sathyaprakash, B. S.",
    title = "{Parametrized tests of post-Newtonian theory using principal component analysis}",
    eprint = "2110.10147",
    archivePrefix = "arXiv",
    primaryClass = "gr-qc",
    doi = "10.1103/PhysRevD.105.084062",
    journal = "Phys. Rev. D",
    volume = "105",
    number = "8",
    pages = "084062",
    year = "2022"
}

@article{Carullo:2021dui,
    author = "Carullo, Gregorio",
    title = "{Enhancing modified gravity detection from gravitational-wave observations using the parametrized ringdown spin expansion coeffcients formalism}",
    eprint = "2102.05939",
    archivePrefix = "arXiv",
    primaryClass = "gr-qc",
    doi = "10.1103/PhysRevD.103.124043",
    journal = "Phys. Rev. D",
    volume = "103",
    number = "12",
    pages = "124043",
    year = "2021"
}

@article{Pompili:2025cdc,
    author = "Pompili, Lorenzo and Maggio, Elisa and Silva, Hector O. and Buonanno, Alessandra",
    title = "{Parametrized spin-precessing inspiral-merger-ringdown waveform model for tests of general relativity}",
    eprint = "2504.10130",
    archivePrefix = "arXiv",
    primaryClass = "gr-qc",
    doi = "10.1103/ng8w-98sz",
    journal = "Phys. Rev. D",
    volume = "111",
    number = "12",
    pages = "124040",
    year = "2025"
}

@article{London:2014cma,
    author = "London, Lionel and Shoemaker, Deirdre and Healy, James",
    title = "{Modeling ringdown: Beyond the fundamental quasinormal modes}",
    eprint = "1404.3197",
    archivePrefix = "arXiv",
    primaryClass = "gr-qc",
    doi = "10.1103/PhysRevD.90.124032",
    journal = "Phys. Rev. D",
    volume = "90",
    number = "12",
    pages = "124032",
    year = "2014",
    note = "[Erratum: Phys.Rev.D 94, 069902 (2016)]"
}

@article{London:2018gaq,
    author = "London, L. T.",
    title = "{Modeling ringdown. II. Aligned-spin binary black holes, implications for data analysis and fundamental theory}",
    eprint = "1801.08208",
    archivePrefix = "arXiv",
    primaryClass = "gr-qc",
    doi = "10.1103/PhysRevD.102.084052",
    journal = "Phys. Rev. D",
    volume = "102",
    number = "8",
    pages = "084052",
    year = "2020"
}

@article{Cheung:2023vki,
    author = "Cheung, Mark Ho-Yeuk and Berti, Emanuele and Baibhav, Vishal and Cotesta, Roberto",
    title = "{Extracting linear and nonlinear quasinormal modes from black hole merger simulations}",
    eprint = "2310.04489",
    archivePrefix = "arXiv",
    primaryClass = "gr-qc",
    doi = "10.1103/PhysRevD.109.044069",
    journal = "Phys. Rev. D",
    volume = "109",
    number = "4",
    pages = "044069",
    year = "2024",
    note = "[Erratum: Phys.Rev.D 110, 049902 (2024), Erratum: Phys.Rev.D 112, 049901 (2025)]"
}

@article{Pacilio:2024tdl,
    author = "Pacilio, Costantino and Bhagwat, Swetha and Nobili, Francesco and Gerosa, Davide",
    title = "{Flexible mapping of ringdown amplitudes for nonprecessing binary black holes}",
    eprint = "2408.05276",
    archivePrefix = "arXiv",
    primaryClass = "gr-qc",
    doi = "10.1103/PhysRevD.110.103037",
    journal = "Phys. Rev. D",
    volume = "110",
    number = "10",
    pages = "103037",
    year = "2024"
}

@article{Ashton:2018jfp,
    author = "Ashton, Gregory and others",
    title = "{BILBY: A user-friendly Bayesian inference library for gravitational-wave astronomy}",
    eprint = "1811.02042",
    archivePrefix = "arXiv",
    primaryClass = "astro-ph.IM",
    doi = "10.3847/1538-4365/ab06fc",
    journal = "Astrophys. J. Suppl.",
    volume = "241",
    number = "2",
    pages = "27",
    year = "2019"
}

@article{Speagle_2020,
   title={dynesty: a dynamic nested sampling package for estimating Bayesian posteriors and evidences},
   volume={493},
   ISSN={1365-2966},
   url={http://dx.doi.org/10.1093/mnras/staa278},
   DOI={10.1093/mnras/staa278},
   number={3},
   journal={Monthly Notices of the Royal Astronomical Society},
   publisher={Oxford University Press (OUP)},
   author={Speagle, Joshua S},
   year={2020},
   month=Feb, pages={3132–3158} }

@article{Damour:2014yha,
    author = "Damour, Thibault and Nagar, Alessandro",
    title = "{A new analytic representation of the ringdown waveform of coalescing spinning black hole binaries}",
    eprint = "1406.0401",
    archivePrefix = "arXiv",
    primaryClass = "gr-qc",
    doi = "10.1103/PhysRevD.90.024054",
    journal = "Phys. Rev. D",
    volume = "90",
    number = "2",
    pages = "024054",
    year = "2014"
}

@article{DelPozzo:2016kmd,
    author = "Del Pozzo, Walter and Nagar, Alessandro",
    title = "{Analytic family of post-merger template waveforms}",
    eprint = "1606.03952",
    archivePrefix = "arXiv",
    primaryClass = "gr-qc",
    doi = "10.1103/PhysRevD.95.124034",
    journal = "Phys. Rev. D",
    volume = "95",
    number = "12",
    pages = "124034",
    year = "2017"
}

@article{Gennari:2023gmx,
    author = "Gennari, Vasco and Carullo, Gregorio and Del Pozzo, Walter",
    title = "{Searching for ringdown higher modes with a numerical relativity-informed post-merger model}",
    eprint = "2312.12515",
    archivePrefix = "arXiv",
    primaryClass = "gr-qc",
    doi = "10.1140/epjc/s10052-024-12550-x",
    journal = "Eur. Phys. J. C",
    volume = "84",
    number = "3",
    pages = "233",
    year = "2024"
}

@unpublished{Suzuki:inprep,
    author = {Suzuki, Motoki and Kubota, Kei-ichiro and Morisaki, Soichiro and Motohashi, Hayato and Watarai, Daiki},
    note   = {In preparation}
}

@article{Morisaki:2025gyu,
    author = "Morisaki, Soichiro and Motohashi, Hayato and Suzuki, Motoki and Watarai, Daiki",
    title = "{Analyzing black-hole ringdowns with orthonormal modes}",
    eprint = "2507.12376",
    archivePrefix = "arXiv",
    primaryClass = "gr-qc",
    reportNumber = "RESCEU-16/25",
    doi = "10.1103/lhkp-w6hm",
    journal = "Phys. Rev. D",
    volume = "112",
    number = "12",
    pages = "124083",
    year = "2025"
}

@article{Suzuki:2026tir,
    author = "Suzuki, Motoki and Kubota, Kei-ichiro and Morisaki, Soichiro and Motohashi, Hayato and Watarai, Daiki",
    title = "{Ringdown analysis of GW250114 with orthonormal modes}",
    eprint = "2605.03576",
    archivePrefix = "arXiv",
    primaryClass = "gr-qc",
    reportNumber = "LIGO-P2600196-v2, LIGO-P2600196-v3",
    doi = "10.1103/6x5z-q9ml",
    journal = "Phys. Rev. D",
    volume = "114",
    number = "4",
    pages = "044099",
    year = "2026"
}

@article{Ma:2022wpv,
    author = "Ma, Sizheng and Mitman, Keefe and Sun, Ling and Deppe, Nils and H{\'e}bert, Fran{\c{c}}ois and Kidder, Lawrence E. and Moxon, Jordan and Throwe, William and Vu, Nils L. and Chen, Yanbei",
    title = "{Quasinormal-mode filters: A new approach to analyze the gravitational-wave ringdown of binary black-hole mergers}",
    eprint = "2207.10870",
    archivePrefix = "arXiv",
    primaryClass = "gr-qc",
    doi = "10.1103/PhysRevD.106.084036",
    journal = "Phys. Rev. D",
    volume = "106",
    number = "8",
    pages = "084036",
    year = "2022"
}

@article{Ma:2023cwe,
    author = "Ma, Sizheng and Sun, Ling and Chen, Yanbei",
    title = "{Black Hole Spectroscopy by Mode Cleaning}",
    eprint = "2301.06705",
    archivePrefix = "arXiv",
    primaryClass = "gr-qc",
    doi = "10.1103/PhysRevLett.130.141401",
    journal = "Phys. Rev. Lett.",
    volume = "130",
    number = "14",
    pages = "141401",
    year = "2023"
}

@article{Nelder:1965,
    author  = {Nelder, J. A. and Mead, R.},
    title   = {A Simplex Method for Function Minimization},
    journal = {The Computer Journal},
    volume  = {7},
    number  = {4},
    pages   = {308--313},
    year    = {1965},
    doi     = {10.1093/comjnl/7.4.308}
}

@article{Virtanen:2019joe,
    author = "Virtanen, Pauli and others",
    title = "{SciPy 1.0--Fundamental Algorithms for Scientific Computing in Python}",
    eprint = "1907.10121",
    archivePrefix = "arXiv",
    primaryClass = "cs.MS",
    doi = "10.1038/s41592-019-0686-2",
    journal = "Nature Meth.",
    volume = "17",
    pages = "261",
    year = "2020"
}

@article{Siegel:2024jqd,
    author = "Siegel, Harrison and Isi, Maximiliano and Farr, Will M.",
    title = "{Analyzing black-hole ringdowns. II. Data conditioning}",
    eprint = "2410.02704",
    archivePrefix = "arXiv",
    primaryClass = "gr-qc",
    reportNumber = "LIGO-P2400296",
    doi = "10.1103/PhysRevD.111.044070",
    journal = "Phys. Rev. D",
    volume = "111",
    number = "4",
    pages = "044070",
    year = "2025"
}

@misc{LVK:2022NoiseCurves,
    author       = {{LIGO--Virgo--KAGRA Collaboration}},
    title        = {{Noise Curves for use in simulations pre-O4}},
    year         = {2022},
    howpublished = {LIGO Document T2200043-v3},
    url          = {https://dcc.ligo.org/LIGO-T2200043/public}
}

@misc{Shi:2026ugj,
    author = "Shi, Jun-Xi and He, Zhen-Tao and Jiang, Tingyuan and Tian, Yu and Yuan, Dan-Dan and Zhang, Hongbao",
    title = "{Modeling QNMs-Filtered Gravitational Waveforms: Approximation Limits and Filtering Effects}",
    eprint = "2610.30031",
    archivePrefix = "arXiv",
    primaryClass = "gr-qc",
    month = "10",
    year = "2026"
}

@article{Varma:2019csw,
    author = "Varma, Vijay and Field, Scott E. and Scheel, Mark A. and Blackman, Jonathan and Gerosa, Davide and Stein, Leo C. and Kidder, Lawrence E. and Pfeiffer, Harald P.",
    title = "{Surrogate models for precessing binary black hole simulations with unequal masses}",
    eprint = "1905.09300",
    archivePrefix = "arXiv",
    primaryClass = "gr-qc",
    doi = "10.1103/PhysRevResearch.1.033015",
    journal = "Phys. Rev. Research.",
    volume = "1",
    pages = "033015",
    year = "2019"
}

\appendix

\section{Dependence on the SVD training grid}
\label{app:svd_grid}
\begin{figure*}[t]
    \centering
    \includegraphics[width=\textwidth]{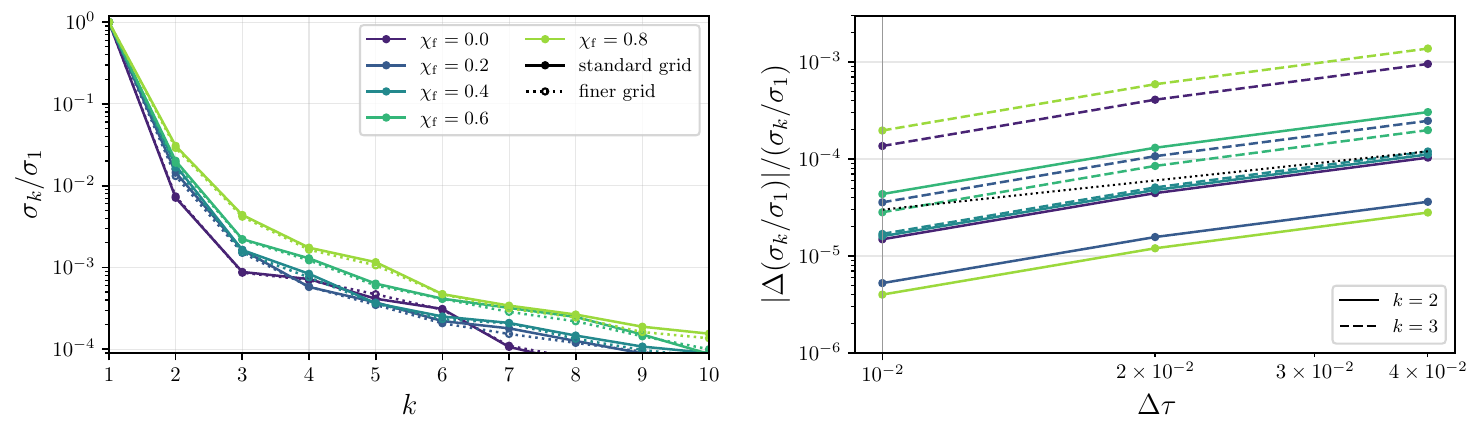}
    \caption{
    Left: singular-value ratios $\sigma_k/\sigma_1$ from the standard (solid lines) and finer (dotted lines) training grids at five representative remnant spins.
    Right: relative changes in $\sigma_2/\sigma_1$ (solid lines) and $\sigma_3/\sigma_1$ (dashed lines) as functions of the time step $\Delta\tau$, measured relative to $\Delta\tau=0.005$.
    The colors correspond to the remnant spins shown in the left panel.
    The vertical line marks the adopted time step $\Delta\tau=0.01$, and the black dotted line indicates a linear dependence on $\Delta\tau$.
    }
    \label{fig:svd_grid_singular_values}
\end{figure*}

To assess the dependence on the training grid, we repeat the SVD with a finer grid ($\Delta q=0.25$ and $\Delta\chi_2=0.05$) at nine remnant spins between $\chi_{\rm f}=0$ and $0.85$.
The left panel of Fig.~\ref{fig:svd_grid_singular_values} compares the singular-value ratios obtained from the standard and finer training grids.
After normalizing the singular values by $\sqrt{N_{\rm train}}$, we find that the first singular value changes by less than $0.3\%$, and the second and third by less than $10\%$.

\begin{figure}[t]
    \centering
    \includegraphics[width=\linewidth]{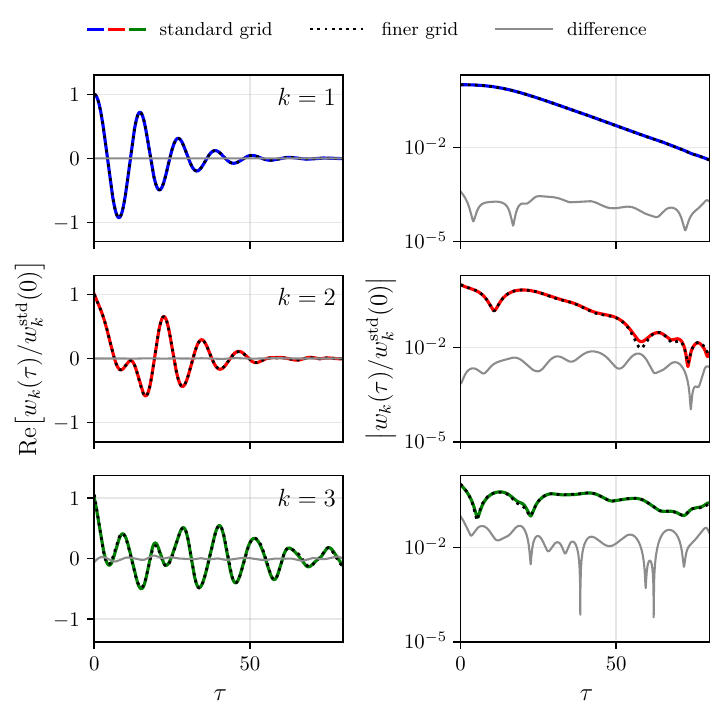}
    \caption{
    Comparison of the first three SBWs at $\chi_{\rm f}=0.7$ obtained from the standard (colored solid lines) and finer (black dotted lines) training grids, together with their differences (gray lines).
    The finer-grid SBWs are phase-aligned with the standard-grid SBWs, and both are normalized by $w_k^{\rm std}(0)$.
    The left and right panels show the real parts and absolute values, respectively.
    }
    \label{fig:svd_grid_sbws}
\end{figure}

We next compare the shapes of the SBWs obtained from the two training grids.
Figure~\ref{fig:svd_grid_sbws} compares the first three SBWs at $\chi_{\rm f}=0.7$.
Quantitatively, the mismatches between the unit-norm SBWs, $1-|\langle w_k^{\rm std},w_k^{\rm fine}\rangle|$, are at most $7\times10^{-6}$, $9\times10^{-4}$, and $5.4\times10^{-2}$ for $k=1,2,3$, respectively, across the nine remnant spins.
These results demonstrate the stability of the leading SBWs, with somewhat larger variations in the third.
The greater sensitivity of the higher-order SBWs may also be influenced by the finite accuracy of the surrogate waveforms, although its contribution cannot be isolated from the dependence on the training-grid sampling.

Finally, we examine the dependence on the time-grid resolution.
The right panel of Fig.~\ref{fig:svd_grid_singular_values} shows the relative changes in the singular-value ratios as functions of the time step $\Delta\tau$.
Halving the time step from $\Delta\tau=0.01$ to $0.005$ changes these ratios by less than $0.03\%$.
Together, these results indicate that the standard training grid and time step are adequate for the present analysis.

\section{Waveform reconstruction for the $(2,2)$ mode across remnant spins}
\label{app:sbw_reconstruction}

\begin{figure*}
    \centering
    \includegraphics[width=0.99\linewidth]{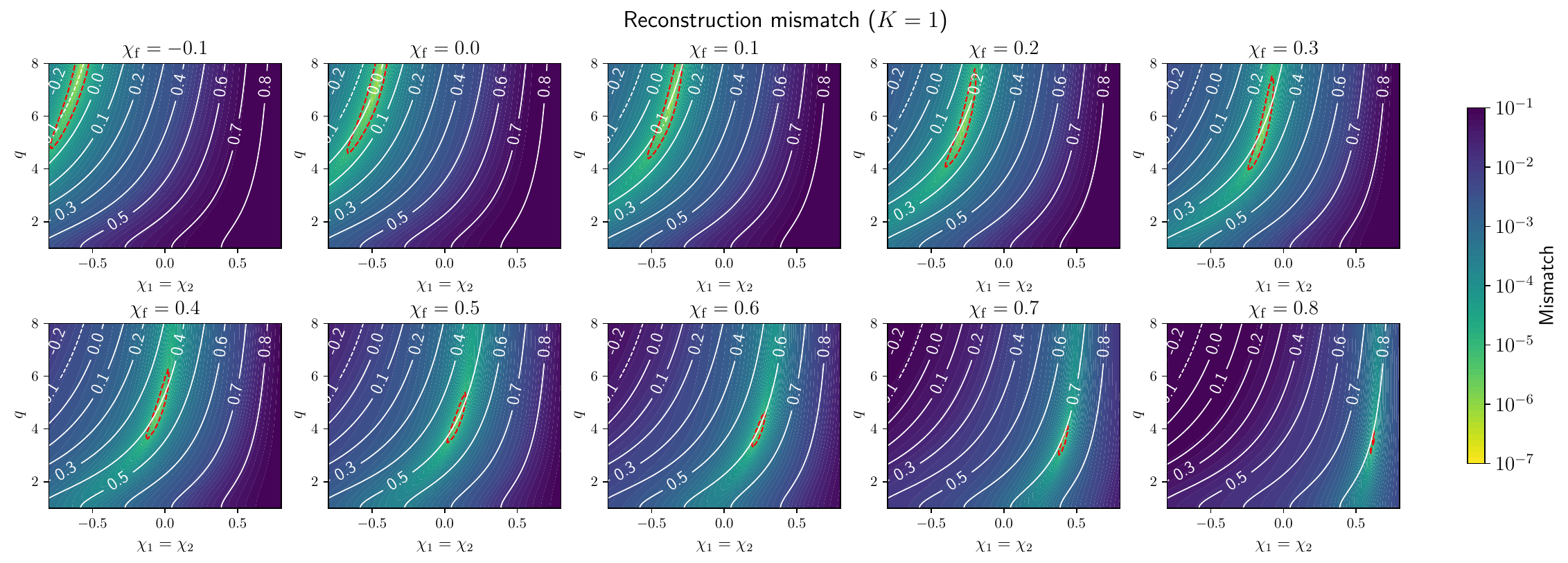}
    \caption{
    Mismatch between individual $(\ell,m)=(2,2)$ post-peak waveforms and the first SBW constructed at different fixed remnant spins $\chi_{\rm f}$.
    Each panel corresponds to a different target remnant spin, as indicated above the panel.
    White contours indicate the remnant spin of the individual binary configurations, while the red dashed curves indicate the reference mismatch of $10^{-5}$.
    }
    \label{fig:sbw_mismatch_various_1}
\end{figure*}

\begin{figure*}
    \centering
    \includegraphics[width=0.99\linewidth]{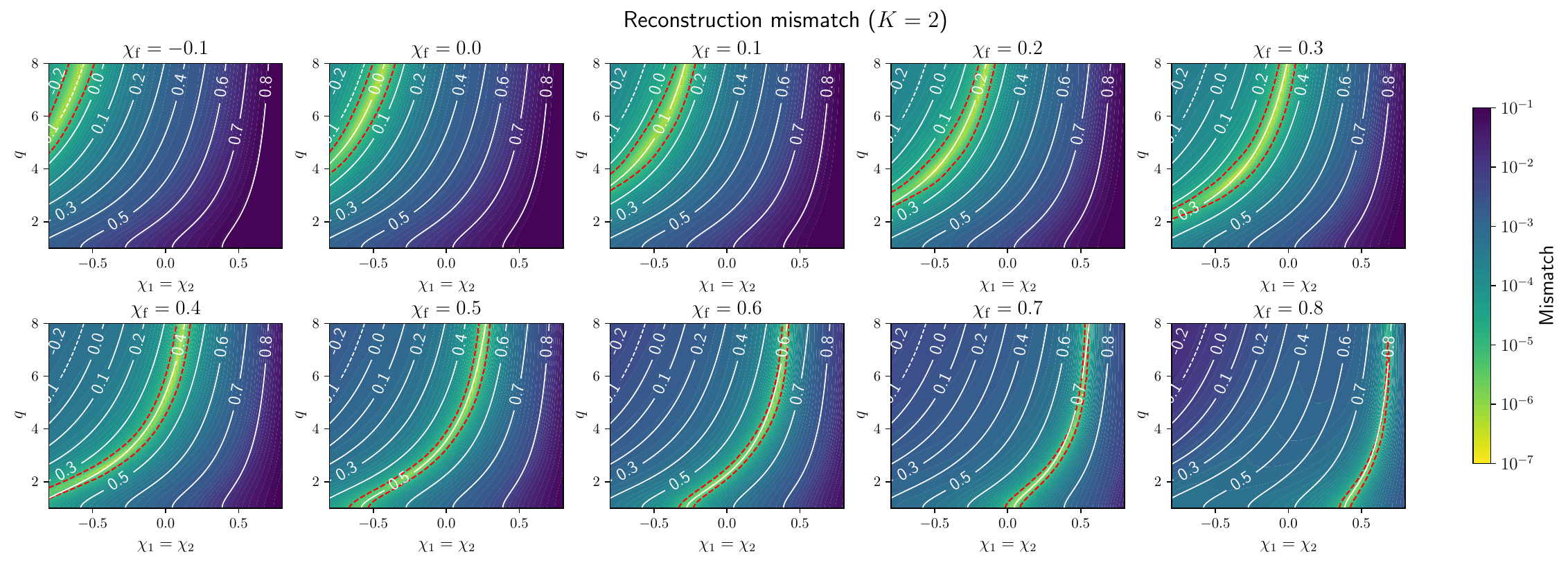}
    \caption{
    Same as Fig.~\ref{fig:sbw_mismatch_various_1}, but using the first two SBWs.
    }
    \label{fig:sbw_mismatch_various_2}
\end{figure*}

\begin{figure*}
    \centering
    \includegraphics[width=0.99\linewidth]{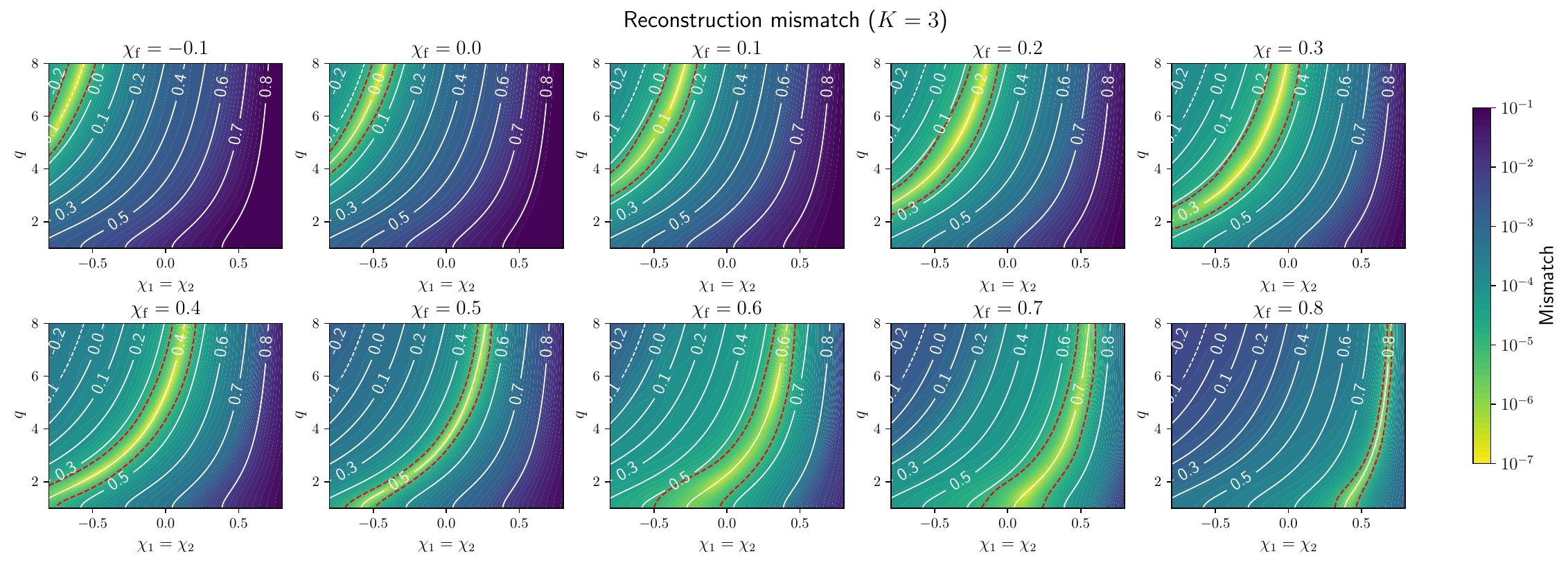}
    \caption{
    Same as Fig.~\ref{fig:sbw_mismatch_various_1}, but using the first three SBWs.
    }
    \label{fig:sbw_mismatch_various_3}
\end{figure*}

We extend the analysis performed in Sec.~\ref{subsec:validation} to different $\chi_{\rm f}$.
Figures~\ref{fig:sbw_mismatch_various_1}--\ref{fig:sbw_mismatch_various_3} show the mismatch distributions for SBWs constructed at different remnant spins, ranging from $\chi_{\rm f}=-0.1$ to $0.8$.
For each target remnant spin, the mismatch is generally minimized near the corresponding remnant-spin contour.
Including additional SBWs reduces the mismatch and broadens the region of accurate reconstruction across the binary parameter space.
These results indicate that the trends observed for $\chi_{\rm f}=0.7$ in Fig.~\ref{fig:sbw_mismatch} persist across a wide range of remnant spins.

\section{Structure of the leading singular basis waveforms for $\chi_{\rm f}=0.7$ across multipoles}
\label{app:sbw_structure}

\begin{figure*}[t]
    \centering
    \begin{minipage}[t]{0.48\textwidth}
        \centering
        \includegraphics[width=0.99\linewidth]{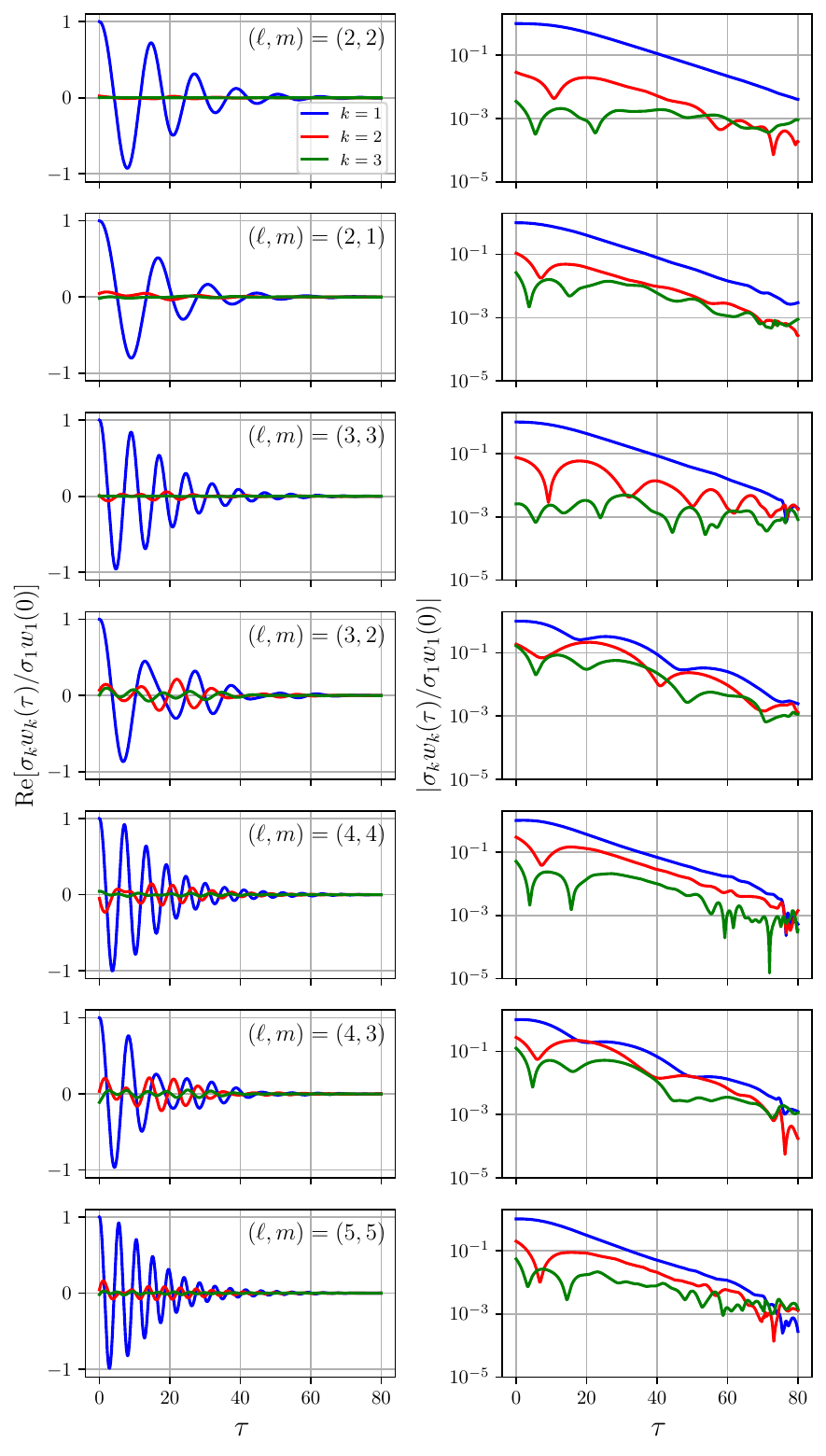}
        \caption{
        Same as Fig.~\ref{fig:svds_chi_f_0p7}, but for different $(\ell,m)$ modes at a fixed remnant spin $\chi_{\rm f}=0.7$.
        From top to bottom, the rows correspond to $(\ell,m)=(2,2),(2,1),(3,3),(3,2),(4,4),(4,3)$, and $(5,5)$.
        }
        \label{fig:sbw_morphology_chif_0.700_all_modes}
    \end{minipage}
    \hfill
    \begin{minipage}[t]{0.48\textwidth}
        \centering
        \includegraphics[width=0.99\linewidth]{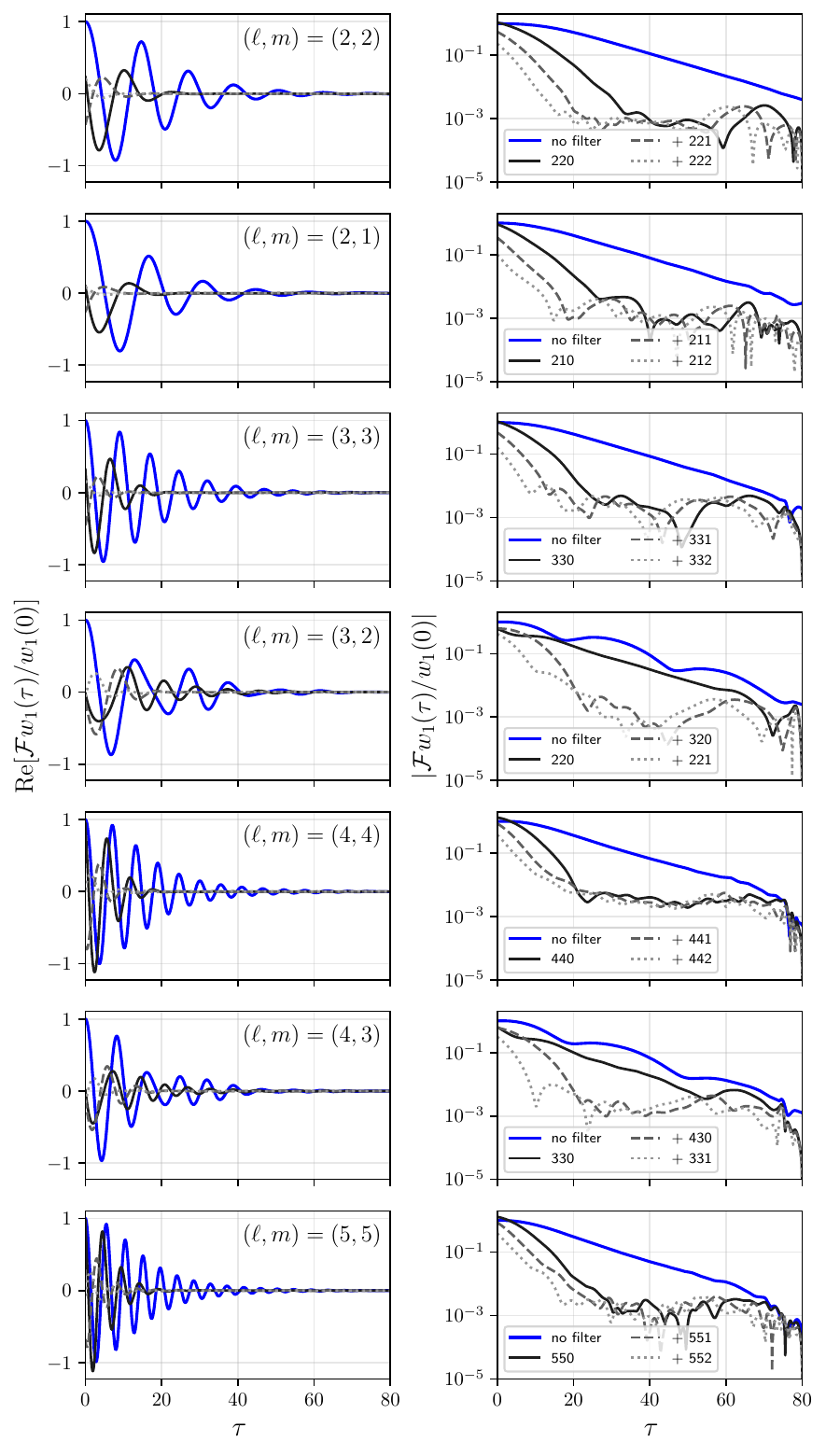}
        \caption{
        Same QNM-filtering analysis as in Fig.~\ref{fig:sbw123_qnm_filter}, but applied to the first SBW of different $(\ell,m)$ modes at a fixed remnant spin $\chi_{\rm f}=0.7$.
        }
        \label{fig:sbw1_qnm_filter_chif_0.700_all_modes}
    \end{minipage}
\end{figure*}

\begin{figure*}[t]
    \centering
    \begin{minipage}[t]{0.48\textwidth}
        \centering
        \includegraphics[width=0.99\linewidth]{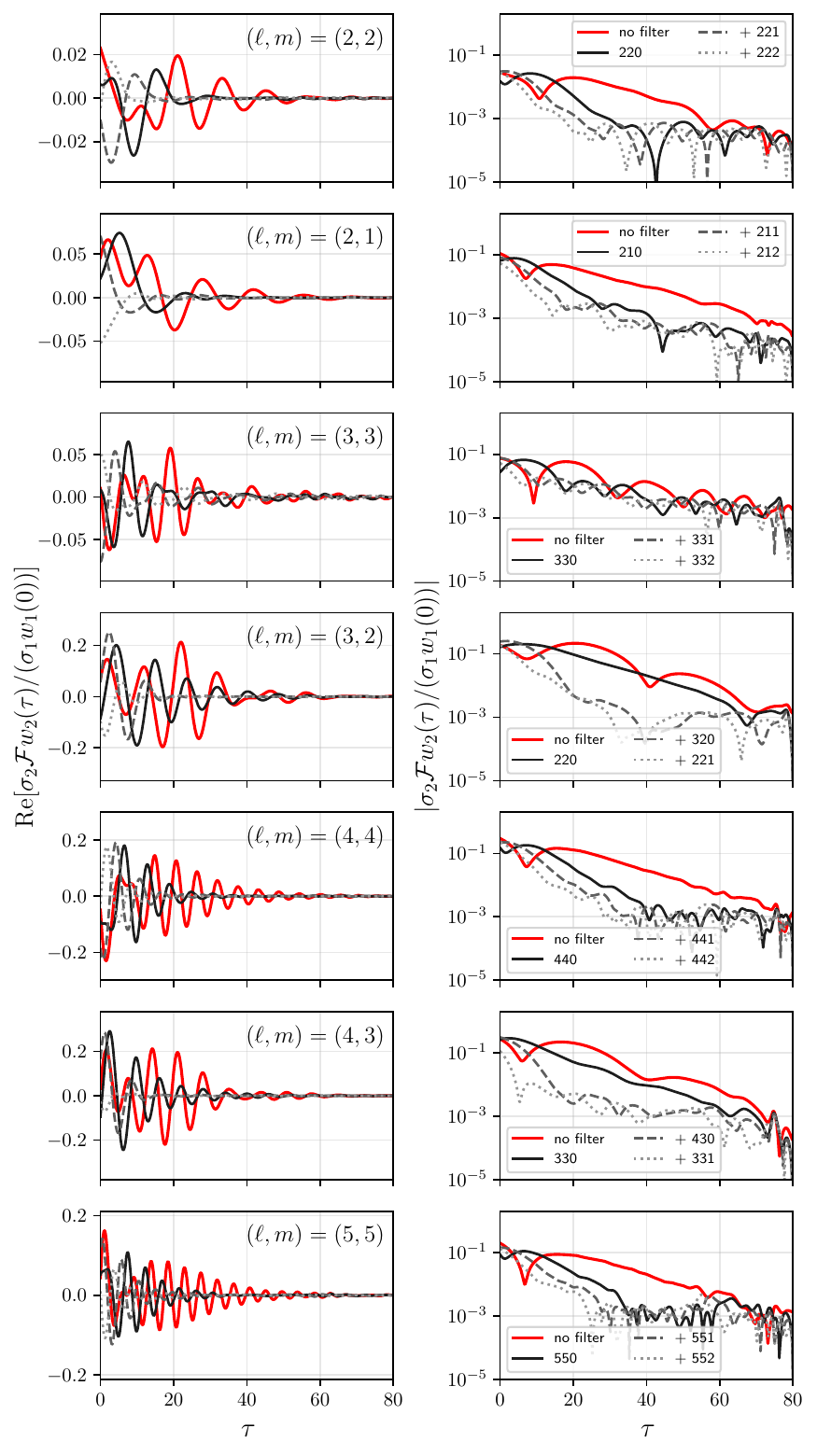}
        \caption{
        Same as Fig.~\ref{fig:sbw1_qnm_filter_chif_0.700_all_modes}, but for the second SBW.
        }
        \label{fig:sbw2_qnm_filter_chif_0.700_all_modes}
    \end{minipage}
    \hfill
    \begin{minipage}[t]{0.48\textwidth}
        \centering
        \includegraphics[width=0.99\linewidth]{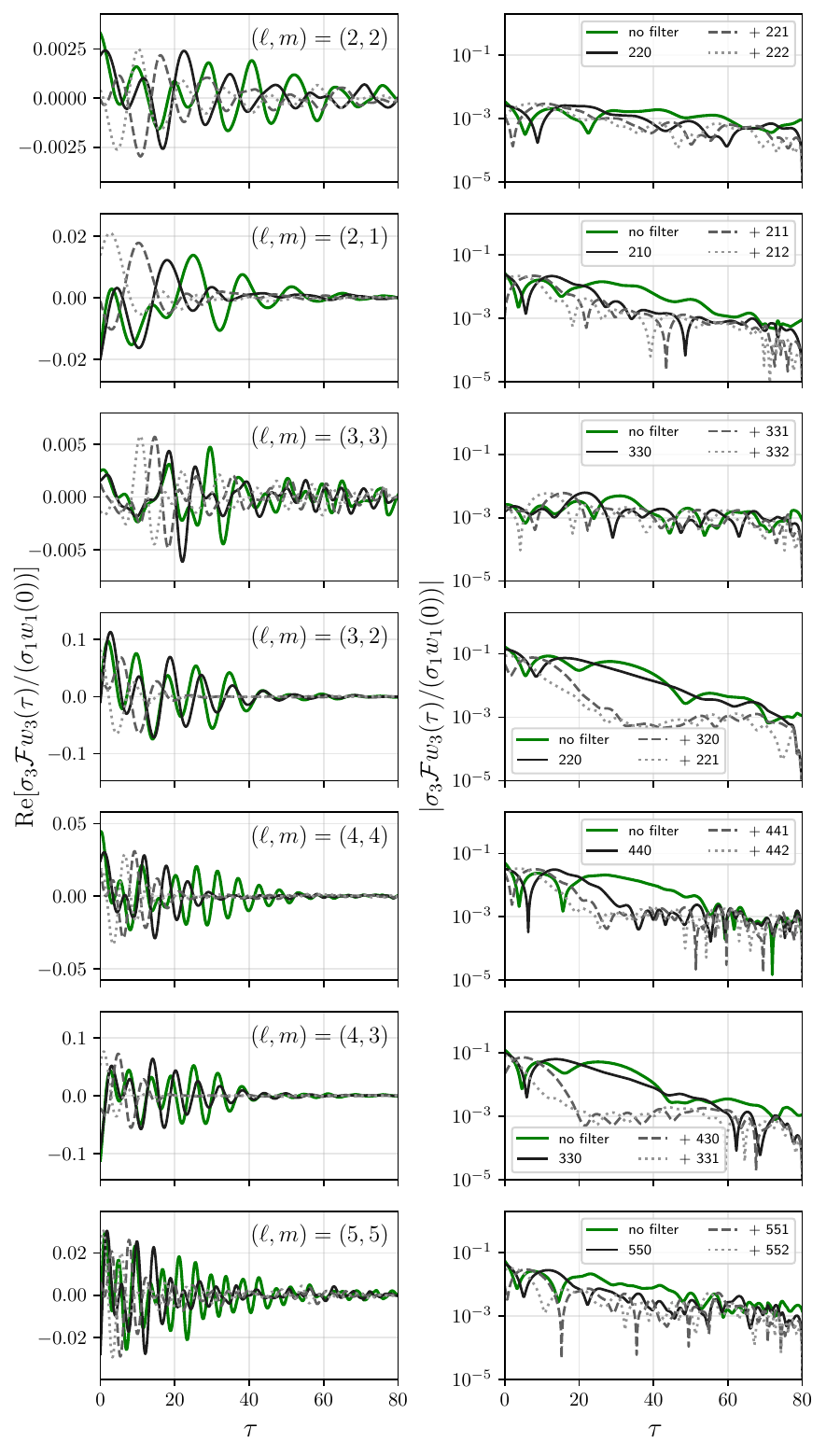}
        \caption{
        Same as Fig.~\ref{fig:sbw1_qnm_filter_chif_0.700_all_modes}, but for the third SBW.
        }
        \label{fig:sbw3_qnm_filter_chif_0.700_all_modes}
    \end{minipage}
\end{figure*}

We extend the analysis of the leading SBWs presented in Sec.~\ref{subsec:sbw_structure} to higher multipoles at a fixed remnant spin $\chi_{\rm f}=0.7$.
Figure~\ref{fig:sbw_morphology_chif_0.700_all_modes} shows the temporal structures of the first three SBWs for different $(\ell,m)$ modes, complementing Fig.~\ref{fig:svds_chi_f_0p7} for the dominant $(2,2)$ mode.
Figures~\ref{fig:sbw1_qnm_filter_chif_0.700_all_modes}--\ref{fig:sbw3_qnm_filter_chif_0.700_all_modes} present the corresponding QNM-filtering results for the first, second, and third SBWs, respectively, extending the analysis shown in Fig.~\ref{fig:sbw123_qnm_filter}.
For the $(3,2)$ and $(4,3)$ modes, we account for spherical--spheroidal mode mixing by applying the filters for the $220$, $320$, and $221$ QNMs and the $330$, $430$, and $331$ QNMs, respectively.

\section{Progenitor dependence across remnant spins and multipoles}
\label{app:coefficients}

\subsection{Dependence on the remnant spin}

\begin{figure*}
    \centering
    \includegraphics[width=0.95\linewidth]{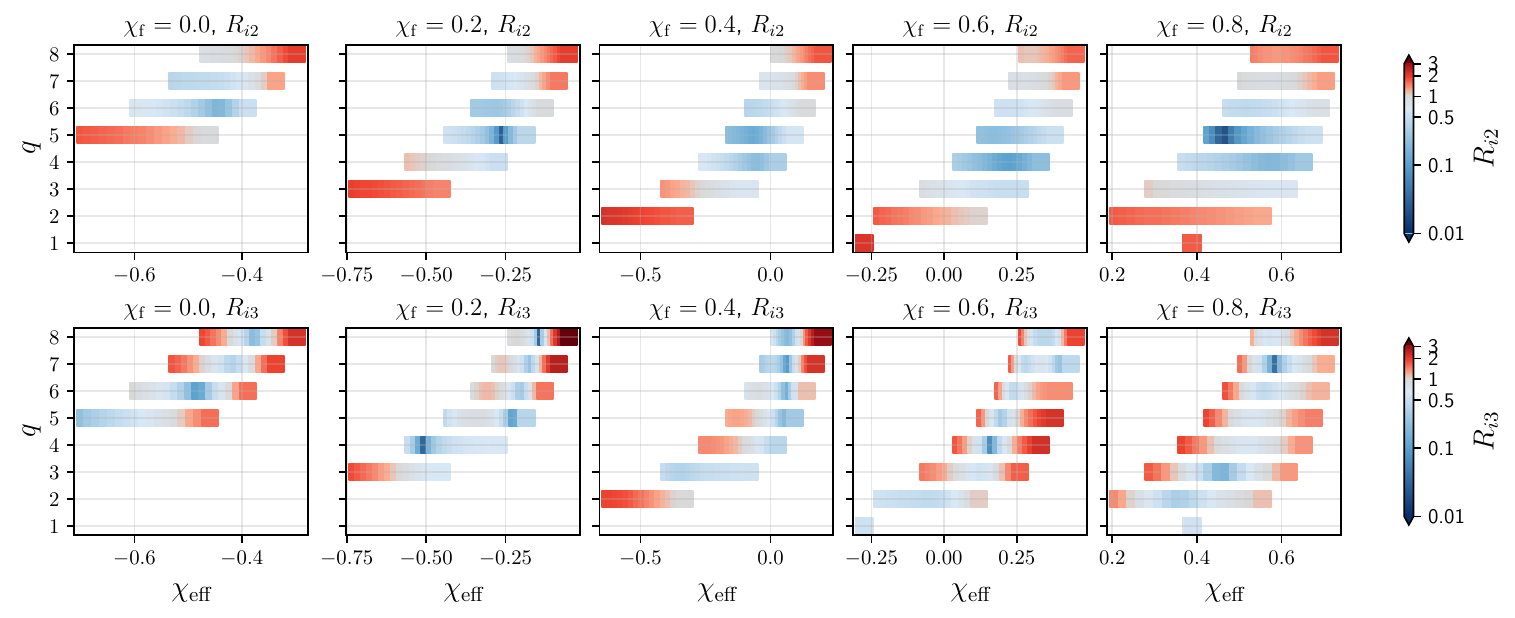}
    \caption{
    Dependence of the normalized SBW expansion coefficients on the progenitor parameters for the dominant $(\ell,m)=(2,2)$ mode at different remnant spins $\chi_{\rm f}$.
    The upper and lower rows show $R_{i2}$ and $R_{i3}$, respectively.
    Each column corresponds to a different fixed remnant spin.
    Only configurations included in the corresponding training sets are shown.
    }
    \label{fig:sbw_coefficients_remnant_spins}
\end{figure*}

We examine whether the progenitor dependence of the SBW coefficients observed at $\chi_{\rm f}=0.7$ persists for other remnant spins.
Figure~\ref{fig:sbw_coefficients_remnant_spins} shows $R_{i2}$ and $R_{i3}$ for the dominant $(2,2)$ mode at $\chi_{\rm f}=0.0,0.2,0.4,0.6$, and $0.8$.
The second SBW generally exhibits a strong mass-ratio dependence, with $R_{i2}$ suppressed at intermediate mass ratios and enhanced toward the edges of the sampled range.
In contrast, the third SBW shows a more pronounced dependence on $\chi_{\rm eff}$ even at fixed mass ratio.
Although the accessible progenitor parameter space varies with $\chi_{\rm f}$, these results suggest that the distinct parameter dependences of the second and third SBWs persist over a broad range of remnant spins.

\subsection{Dependence on the multipole}

\begin{figure*}
    \centering
    \includegraphics[width=0.99\linewidth]{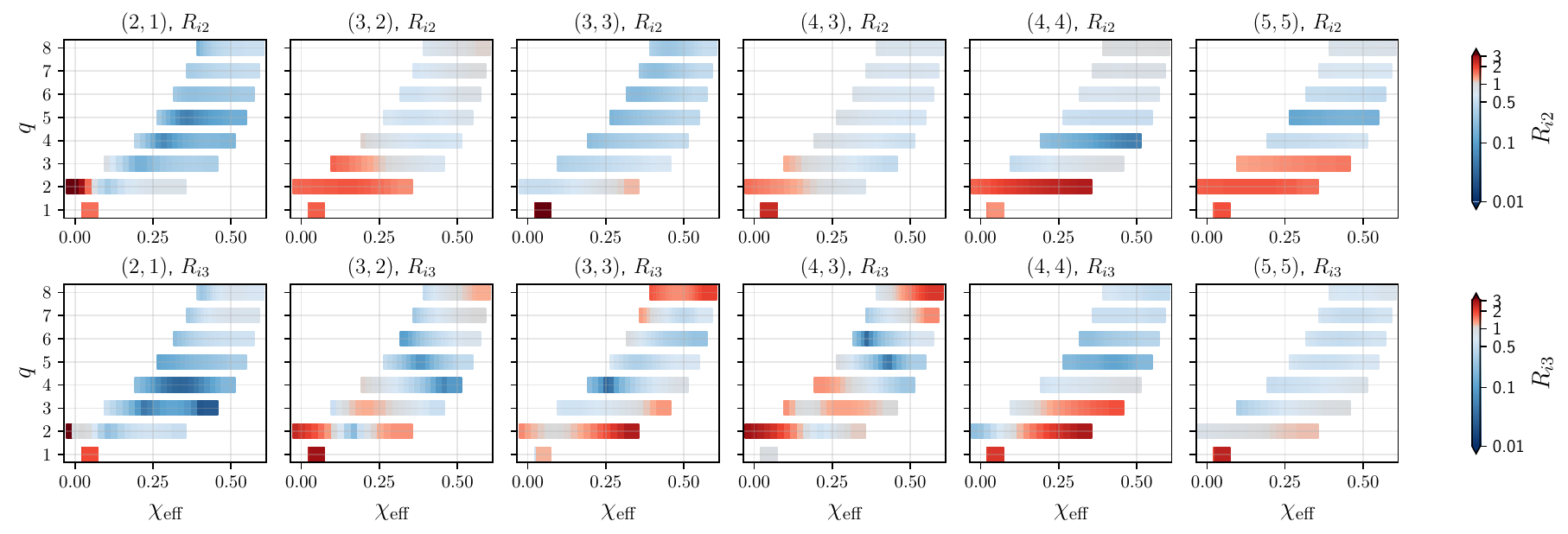}
    \caption{
    Dependence of the normalized SBW expansion coefficients on the progenitor parameters for different $(\ell,m)$ modes at a fixed remnant spin $\chi_{\rm f}=0.7$.
    The upper and lower rows show $R_{i2}$ and $R_{i3}$, respectively.
    Each column corresponds to a different multipole.
    }
    \label{fig:sbw_coefficients_multipoles}
\end{figure*}

We further examine the progenitor dependence of the SBW coefficients for higher multipoles at a fixed remnant spin $\chi_{\rm f}=0.7$.
Figure~\ref{fig:sbw_coefficients_multipoles} shows the distributions of $R_{i2}$ and $R_{i3}$ for six multipoles other than $(2,2)$.
The second SBW generally exhibits a strong mass-ratio dependence across the multipoles, although the detailed distributions differ among them.
In contrast, the progenitor dependence of the third SBW is more strongly mode dependent.
For the $(3,3)$ mode, $R_{i3}$ shows a pronounced dependence on $\chi_{\rm eff}$, similar to the $(2,2)$ mode, whereas the $(4,4)$ and $(5,5)$ modes exhibit stronger mass-ratio dependence.
The remaining multipoles show more complicated dependence on both the mass ratio and component spins.
These results indicate that the subleading SBWs encode progenitor-dependent waveform variations whose detailed properties differ among multipoles.

\section{Injection recoveries starting $6\,t_{M_{\rm f}^{\rm inj}}$ after the peak}
\label{app:injection_recovery}

\begin{table}
    \centering
    \caption{
    Optimal network SNRs of the injections in Table~\ref{tb:injection_configs} when the analysis starts at $6\,t_{M_{\rm f}^{\rm inj}}$ after the peak.
    The injections are unchanged and normalized to a network SNR of 40 from the peak.
    The corresponding single-detector SNRs range from 17.4 to 22.3 in H1 and from 19.6 to 25.5 in L1.
    }
    \label{tb:injection_snr_6tMf}
    \setlength{\tabcolsep}{9pt}
    \renewcommand{\arraystretch}{1.2}
    \begin{tabular}{cccc}
        \hline\hline
        $\chi_{\rm f}\backslash q$
        & $1.5$ & $3.5$ & $6.5$ \\
        \hline
        $0.0$ & --     & --     & $26.2$ \\
        $0.2$ & --     & $27.3$ & $28.6$ \\
        $0.4$ & $27.5$ & $33.1$ & $28.5$ \\
        $0.6$ & $32.6$ & $33.6$ & $33.6$ \\
        $0.7$ & $29.1$ & $32.9$ & $31.1$ \\
        $0.8$ & $30.9$ & $33.8$ & $31.4$ \\
        \hline\hline
    \end{tabular}
\end{table}

\begin{figure*}
    \centering
    \includegraphics[width=0.9\linewidth]{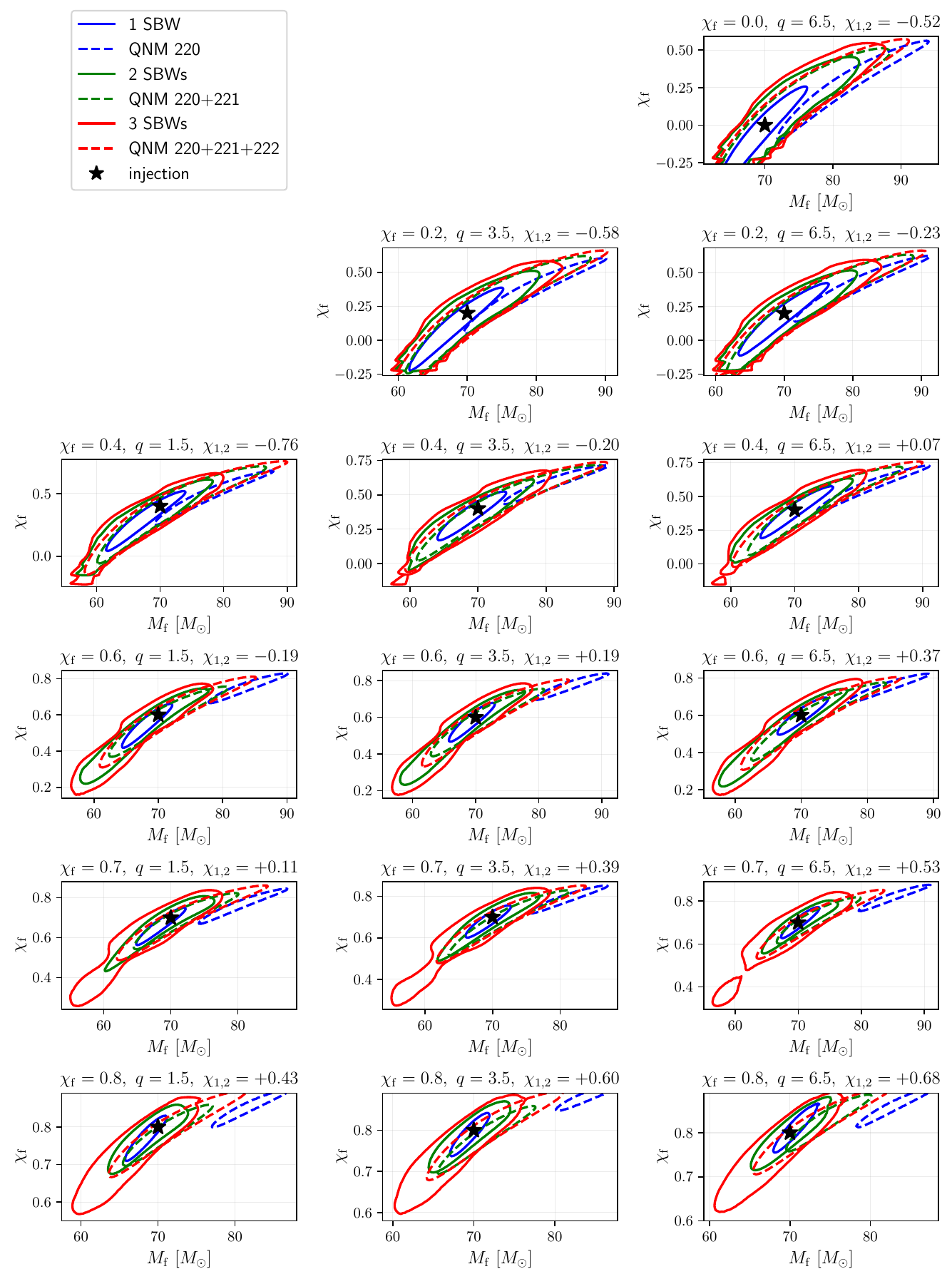}
    \caption{
    Same as Fig.~\ref{fig:inj_recovery_various_config}, but with the analyses starting $6\,t_{M_{\rm f}^{\rm inj}}$ after the peak.
    The corresponding network SNRs are listed in Table~\ref{tb:injection_snr_6tMf}.
    }
    \label{fig:inj_recovery_various_config_6tMf}
\end{figure*}

We repeat the injection-recovery analyses in Sec.~\ref{sec:GW_data_analysis} with the analysis starting at $6t_{M_{\rm f}^{\rm inj}}$ after the amplitude peak.
This choice is motivated by recent ringdown analyses of GW250114, which found that the 220+221 QNM model describes the observed signal consistently with the expected exponential decay from approximately $6\,t_{M_{\rm f}}$ onward~\cite{LIGOScientific:2025rid,LIGOScientific:2025wao}, corresponding to $2.07\,{\rm ms}$ for the injected remnant mass $M_{\rm f}^{\rm inj}=70\,M_\odot$.
Although this time does not necessarily define the onset of practical validity of the QNM model for all BBH merger configurations, we adopt this as a reference for comparing the SBW and conventional QNM models.

We perform the same zero-noise injection recoveries as in Sec.~\ref{sec:GW_data_analysis}, with their amplitudes normalized to yield the post-peak network SNR of 40.
The resulting optimal network SNRs range from approximately 26 to 34, as summarized in Table~\ref{tb:injection_snr_6tMf}.

Figure~\ref{fig:inj_recovery_various_config_6tMf} shows that the credible regions become broader than those obtained from the peak, as expected from the smaller SNR.
The SBW-based templates remain consistent with the injected remnant mass and spin within the 90\% credible regions for all configurations.
In contrast, the 220+221 QNM model shows substantially improved agreement with the injected values at the later start time.
This improvement is consistent with the expectation that higher overtones and other early-time contributions omitted from the 220+221 model become less significant at later times, allowing the truncated QNM model to describe the signal more accurately.

\end{document}